\documentclass[preprintnumbers,superscriptaddress,showkeys,byrevtex]{revtex4}
\usepackage{amsmath,amsfonts,amssymb,amscd,amsxtra,amsthm}
\usepackage{graphicx}
\usepackage{epstopdf}
\usepackage{bm}
\usepackage{feynmp}
\usepackage{feynmp-auto}
\usepackage{amsmath,amsfonts,amssymb,amscd,amsxtra,amsthm}
\usepackage{orcidlink}
\usepackage{stackengine}
\usepackage{subcaption}
\usepackage{tikz-feynman}
\usepackage{pgfplots}
\usepgflibrary{plotmarks}
\begin{document}
\preprint{PKNU-NuHaTh-2026}
\title{Pole structure and the emergence of $H$-like states\\ in coupled-channel $\Lambda\Lambda$--$\Xi N$ scattering}
\author{Seung-il Nam\,\orcidlink{0000-0001-9603-9775}}
\affiliation{Department of Physics, Pukyong National University (PKNU), Busan 48513, Republic of Korea}
\affiliation{Asia Pacific Center for Theoretical Physics (APCTP), Pohang 37673, Republic of Korea}
\author{Woo Seung Jung\,\orcidlink{0000-0002-5795-2243}}
\affiliation{Advanced Science Research Center, Japan Atomic Energy Agency, Tokai 319-1195, Japan}
\author{Jung Keun Ahn\,\orcidlink{0000-0002-5795-2243}}
\email[Corresponding author: ]{ahnjk@korea.ac.kr}
\affiliation{Department of Physics, Korea University, Seoul 02841, Republic of Korea}
\date{\today}
\begin{abstract}
We investigate the compatibility of an $H$-like state with constraints on the $S=-2$, ${}^1S_0$ baryon-baryon interaction using a six-channel approach with physical masses. Model 1 combines finite-range pseudoscalar-meson exchange with ESC16 couplings and SU(3)-symmetric contact terms, while Model 2 additionally introduces a bare flavor-singlet six-quark state. Both models are fitted to $\Lambda\Lambda$ and lattice-QCD $\Xi N$ scattering lengths and J-PARC E42 cross sections. Model 1 reproduces the data ($\chi^2=11.4$) without a bound $H$ or an adjacent-sheet resonance, disfavoring a hadronically generated $\Xi N$ quasibound state. Model 2 yields a pole at $(2240.2-0.49i)$ MeV ($\chi^2=9.4$), preserving negative scattering-length real parts. Its mass ranges from $2233$ to $2250$ MeV for $\Delta\chi^2=1$. The elementariness $Z=0.95-0.03i$ indicates predominantly bare-state character within the model, rather than a six-quark probability. The improvement is not statistically significant. Including momentum-dependent contact terms and lattice effective ranges further constrains the hadronic scenario, while a hybrid pole remains possible with a conditional, cutoff-dependent width limit of $0.1$--$0.3$ MeV for $\Delta\chi^2=4$. Our results strongly constrain a near-threshold molecular $H$ without excluding or establishing a narrow, predominantly compact $H$-like state.
\end{abstract}
\maketitle
\section{Introduction}
The baryon-baryon interaction in the strangeness $S=-2$ sector has attracted continuous interest since Jaffe predicted a deeply bound flavor-singlet six-quark state, the $H$ dibaryon, in the bag model~\cite{Jaffe:1976yi}; see also the quark-model analysis of flavor-octet dibaryons in Ref.~\cite{Oka:1988yq}. In the hadronic picture the $H$ dibaryon would show up in the ${}^1S_0$ partial wave with isospin $I=0$, where the $\Lambda\Lambda$, $\Xi N$, and $\Sigma\Sigma$ channels couple to the SU(3) singlet. Whether such a state exists as a bound state below the $\Lambda\Lambda$ threshold, as a quasibound state or resonance close to the $\Xi N$ threshold, or only as a virtual state is a long-standing question.

Experimentally, the observation of the double-$\Lambda$ hypernucleus ${}^{\;\;6}_{\Lambda\Lambda}\mathrm{He}$ (the Nagara event)~\cite{Takahashi:2001nm} rules out an $H$ dibaryon that is bound more deeply than the two $\Lambda$ hyperons in that nucleus, i.e., by more than about $7$ MeV, and indicates that the $\Lambda\Lambda$ interaction is only weakly attractive. Further information on the $S=-2$ interaction comes from $\Xi$ hypernuclei~\cite{Nakazawa:2015joa,Hayakawa:2020oam}. Enhancements of the $\Lambda\Lambda$ invariant-mass spectrum near threshold were reported in $(K^-,K^+)$ reactions on carbon~\cite{Ahn:1998fj,Yoon:2007aq}, whereas dedicated searches in $\Upsilon(1S,2S)$ decays~\cite{Kim:2013vym} and in heavy-ion collisions~\cite{ALICE:2015udw} found no signal.  The J-PARC E42 Collaboration has collected data for a high-statistics search near the $\Lambda\Lambda$ and $\Xi^-p$ thresholds~\cite{Ahn:2018qak}. Two-particle momentum correlations measured in high-energy collisions have become a complementary source of information: the $\Lambda\Lambda$ correlation function~\cite{STAR:2014dcy,ALICE:2018ysd,ALICE:2019eol} and its analyses~\cite{Morita:2014kza} point to a shallow attractive interaction, and the $p\Xi^-$ correlation function shows that the $\Xi N$ interaction is attractive~\cite{ALICE:2019hdt,ALICE:2020mfd}. Direct scattering data are very scarce; for the $\Xi^-p$ system only a few events and upper limits were available~\cite{Ahn:2005jz}. Recently, the J-PARC E42 Collaboration deduced the $\Xi^-p\to\Lambda\Lambda$ cross section for $\Xi^-$ momenta between $0.41$ and $0.65$ GeV/$c$ from the ${}^{12}\mathrm{C}(K^-,K^+\Lambda\Lambda)$ reaction~\cite{Jung:2025hrx}.

On the theoretical side, lattice QCD calculations at unphysically large quark masses found a bound $H$ dibaryon~\cite{Beane:2010hg,Inoue:2010es,Inoue:2011ai,Green:2021qol}, and chiral extrapolations suggested that at the physical point it is shifted above the $\Lambda\Lambda$ or even above the $\Xi N$ threshold~\cite{Haidenbauer:2011ah,Haidenbauer:2011za}. The coupled-channel $\Lambda\Lambda$--$N\Xi$ potential obtained by the HAL QCD Collaboration near the physical point~\cite{Sasaki:2019qnh} supports neither a bound $H$ dibaryon nor a quasibound state below the $N\Xi$ threshold, and it describes the measured $\Lambda\Lambda$ and $p\Xi^-$ correlation functions~\cite{Kamiya:2021hdb}. Phenomenological potentials have been constructed in the meson-exchange picture, notably the Nijmegen soft-core~\cite{Rijken:1998yy,Stoks:1999bz} and extended-soft-core (ESC) models~\cite{Rijken:2006kg,Nagels:2014qqa,Nagels:2015lfa,Nagels:2020oqo}, and in the quark model~\cite{Fujiwara:2006yh}. In chiral effective field theory (EFT) the $S=-2$ interaction was derived at leading order (LO)~\cite{Polinder:2007mp} and next-to-leading order (NLO)~\cite{Haidenbauer:2015zqb}, building on the corresponding hyperon-nucleon studies~\cite{Polinder:2006zh,Haidenbauer:2013oca,Haidenbauer:2019boi}; a covariant formulation is given in Ref.~\cite{Li:2018tbt}. In the $S=-1$ sector the interaction is now being constrained by differential cross sections of $\Sigma^\pm p$ scattering measured by the J-PARC E40 Collaboration~\cite{J-PARCE40:2021qxa,J-PARCE40:2021bgw,J-PARCE40:2022nvq} and by combined analyses of scattering data and correlation functions~\cite{Mihaylov:2023ahn}; data of comparable quality do not yet exist for $S=-2$. The scattering length $a_{\Lambda\Lambda}$ has been constrained from hypernuclear few-body calculations~\cite{Filikhin:2002wm,Hiyama:2010zz}, from a dispersive analysis of the $\Lambda\Lambda$ invariant-mass spectrum~\cite{Gasparyan:2011kg}, and from the correlation function~\cite{Morita:2014kza}, with the result $-1.25~\mathrm{fm}<a_{\Lambda\Lambda}<-0.56~\mathrm{fm}$ in the latter analysis.

Given that the existing constraints point to the absence of a bound $H$ dibaryon, the more informative questions are: \emph{can an $H$-like state exist close to the $\Lambda\Lambda$ and $\Xi N$ thresholds without contradicting the available constraints, and if so, in which form?} In this work we address these questions with a deliberately simple and transparent framework. We work in the particle basis with physical masses, so that the isospin-breaking splitting of the $\Xi^0 n$ and $\Xi^-p$ thresholds, which is comparable to the widths of the poles of interest, is treated explicitly, and we solve the full off-shell Lippmann-Schwinger (LS) equation with a sharp cutoff. Two models are compared. In Model 1 the interaction kernel consists of the finite-range part of the exchange of the pseudoscalar-meson nonet, with pseudovector (PV) baryon-baryon-meson couplings taken from the Nijmegen ESC16 model~\cite{Nagels:2014qqa,Nagels:2015lfa,Nagels:2020oqo}, and of three SU(3)-symmetric contact terms, which represent the short-range dynamics. In this model an $H$-like state can only be generated dynamically by the baryon-baryon interaction. In Model 2 a bare flavor-singlet six-quark state, as suggested by the quark-model origin of the $H$ dibaryon~\cite{Jaffe:1976yi} and as assumed in the chiral extrapolation of Ref.~\cite{Shanahan:2011su}, is coupled to the baryon-baryon channels in addition, in the spirit of Ref.~\cite{Yamaguchi:2016kxa}. The physical state then is a hybrid of a compact six-quark configuration and baryon-baryon components. The parameters of both models are determined from the available low-energy information, and the poles of the amplitude are located on the relevant Riemann sheets. The robustness of the results against momentum-dependent contact terms, which allow the lattice effective ranges to be described, is examined explicitly. The effects of the regulator, of other coupling constants, of form factors, and of SU(3)-breaking contact terms were also examined and are summarized without being presented in detail.

The distinctive aspect of this study is not the introduction of a bare $H$ field itself, but the simultaneous confrontation of the hadronic and hybrid scenarios with lattice-QCD threshold parameters and the J-PARC E42 cross sections in the physical six-channel basis. In particular, we examine whether a pole can coexist with negative real parts of the $\Xi N$ scattering lengths, how the effective ranges constrain its width, and how a narrow pole and a threshold cusp may be distinguished in schematic invariant-mass spectra.

The paper is organized as follows. The formalism is described in Sec.~\ref{sec:form}. Numerical results are presented and discussed in Sec.~\ref{sec:res}. Section~\ref{sec:sum} is devoted to a summary and future perspectives. The SU(3) content of the contact potentials and the conventions for the cross sections are collected in the Appendices.
\section{Formalism}
\label{sec:form}
\subsection{Channels and scattering equation}
The total charge $Q=0$, $S=-2$ two-baryon states that couple to the ${}^1S_0$ partial wave are
\begin{equation}
\label{eq:channels}
\Lambda\Lambda,\quad \Xi^0 n,\quad \Xi^- p,\quad \Sigma^0\Lambda,\quad \Sigma^0\Sigma^0,\quad \Sigma^+\Sigma^-,
\end{equation}
with thresholds at $2231.37$, $2254.43$, $2259.98$, $2308.33$, $2385.28$, and $2386.82$ MeV, respectively, for the baryon masses of Ref.~\cite{ParticleDataGroup:2024cfk}. Since the spin-singlet $S$-wave state of two octet baryons must be symmetric in flavor, each channel $i=(B_1B_2)$ is represented by the normalized flavor-symmetric combination. The partial-wave LS equation for the transition amplitude reads
\begin{equation}
\label{eq:LS}
T_{ij}(p',p;\sqrt{s})=V_{ij}(p',p)+\sum_k\int_0^{\Lambda}\frac{dq\,q^2}{2\pi^2}\,V_{ik}(p',q)\,g_k(q;\sqrt{s})\,T_{kj}(q,p;\sqrt{s}),
\end{equation}
where $\Lambda$ is a sharp cutoff on the relative momentum and
\begin{equation}
\label{eq:prop}
g_k(q;\sqrt{s})=\frac{M_{k1}M_{k2}}{\omega_{k1}\omega_{k2}}\,\frac{2W_k}{s-W_k^2+i\epsilon},\qquad W_k=\omega_{k1}+\omega_{k2},\quad \omega_{ki}=\sqrt{M_{ki}^2+q^2},
\end{equation}
is a relativistic two-baryon propagator that reduces to $(\sqrt{s}-W_k)^{-1}$ in the nonrelativistic limit. For a momentum-independent kernel, $V_{ij}=C_{ij}$, Eq.~\eqref{eq:LS} becomes algebraic,
\begin{equation}
\label{eq:onshell}
T=\left[1-C\,G\right]^{-1}C,\qquad G_k(\sqrt{s})=\int_0^{\Lambda}\frac{dq\,q^2}{2\pi^2}\,g_k(q;\sqrt{s}),
\end{equation}
which is the on-shell-factorized form widely used in unitarized approaches~\cite{Oller:1997ti}. The loop function satisfies $\mathrm{Im}\,G_k=-\rho_k$ above threshold with the phase-space factor
\begin{equation}
\rho_k=\frac{k_k\,M_{k1}M_{k2}}{2\pi\sqrt{s}},
\end{equation}
$k_k$ being the on-shell momentum of channel $k$. The $S$ matrix among the open channels is
\begin{equation}
\label{eq:S}
S_{ij}=\delta_{ij}-2i\sqrt{\rho_i\rho_j}\,T_{ij},
\end{equation}
and the elastic amplitude is normalized as $f_i=-(M_{i1}M_{i2}/2\pi\sqrt{s})\,T_{ii}=1/(k_i\cot\delta_i-ik_i)$. We use the convention $k\cot\delta=-1/a+r k^2/2+\cdots$ for the scattering length $a$ and the effective range $r$, in which a negative $a$ is characteristic of a weakly attractive single-channel interaction without a near-threshold bound state. The sign alone is not a general criterion for the absence of bound states. For channels with lower-lying open channels $a$ and $r$ are complex. The contribution of the ${}^1S_0$ partial wave to the unpolarized cross section is
\begin{equation}
\label{eq:xsec}
\sigma_{i\to f}=(1+\delta_{B_1B_2})\,\frac{\pi}{4k_i^2}\left|\delta_{fi}-S_{fi}\right|^2,
\end{equation}
where the factor $1/4$ is the spin-singlet weight and $\delta_{B_1B_2}=1$ if the two baryons in the initial state are identical. The convention for identical particles and the detailed-balance relation implied by Eq.~\eqref{eq:xsec} are discussed in Appendix~\ref{app:xsec}.

\subsection{SU(3) contact interaction}
At leading order (LO) in the chiral expansion~\cite{Weinberg:1990rz} the short-distance interaction between two octet baryons is given by six SU(3)-symmetric four-baryon contact terms without derivatives~\cite{Polinder:2006zh,Petschauer:2013uua}. For the flavor-symmetric ${}^1S_0$ states only the irreducible representations $\bm{27}$, $\bm{8}_s$, and $\bm{1}$ of $\bm{8}\otimes\bm{8}$ contribute~\cite{deSwart:1963pdg,Dover:1990id}, and the contact potential takes the form
\begin{equation}
\label{eq:contact}
V^{\rm ct}_{ij}=C^{27}P^{27}_{ij}+C^{8_s}P^{8_s}_{ij}+C^{1}P^{1}_{ij},
\end{equation}
with three LECs $C^{27}$, $C^{8_s}$, and $C^{1}$. The projectors $P^{R}$ are obtained numerically in the particle basis by diagonalizing the quadratic Casimir operator of the total SU(3) on the 64-dimensional two-baryon flavor space and projecting on the flavor-symmetric states of Eq.~\eqref{eq:channels}. The resulting coefficients reproduce the known decomposition~\cite{Polinder:2007mp}, e.g., $V^{\rm ct}_{\Lambda\Lambda,\Lambda\Lambda}=(27C^{27}+8C^{8_s}+5C^{1})/40$; the complete set in the isospin basis is given in Appendix~\ref{app:su3}. In the limit of exact isospin symmetry the $\Lambda\Lambda\to\Sigma^0\Lambda$ element vanishes, and in the present calculation this transition is induced by the mass splittings within the isospin multiplets and by $\Lambda$-$\Sigma^0$ mixing in the meson-exchange kernel (see below).

\subsection{Pseudoscalar-meson exchange with pseudovector coupling}
The pseudoscalar mesons $P=\pi,K,\eta,\eta'$ are coupled to the baryons with the PV interaction
\begin{equation}
\label{eq:LPV}
\mathcal{L}_{B'BP}=\frac{f_{B'BP}}{m_{\pi^+}}\,\bar{B}'\gamma^\mu\gamma_5 B\,\partial_\mu P,
\end{equation}
where the charged-pion mass $m_{\pi^+}$ is the conventional scaling mass~\cite{Rijken:1998yy}. In the static limit the vertex reduces to $(f_{B'BP}/m_{\pi^+})\,\bm{\sigma}\cdot\bm{q}$, independently of the baryon masses, and the one-meson-exchange (OME) potential for $B_1B_2\to B_3B_4$ becomes
\begin{equation}
V^{\rm OME}(\bm{q})=-\frac{f_{B_3B_1P}f_{B_4B_2P}}{m_{\pi^+}^2}\,\frac{(\bm{\sigma}_1\cdot\bm{q})(\bm{\sigma}_2\cdot\bm{q})}{\bm{q}^2+m_P^2},\qquad \bm{q}=\bm{p}'-\bm{p}.
\end{equation}
Its projection on the ${}^1S_0$ partial wave is
\begin{equation}
\label{eq:OME}
V^{\rm OME}_{ij}(p',p)=\sum_{P}\frac{\mathcal{F}^{P}_{ij}}{m_{\pi^+}^2}\left[1-m_P^2\,Q_0(p',p;m_P)\right],\qquad
Q_0(p',p;m)=\frac{1}{4p'p}\ln\frac{(p'+p)^2+m^2}{(p'-p)^2+m^2},
\end{equation}
where $\mathcal{F}^{P}_{ij}$ denotes the product of the two coupling constants summed over all direct and exchange (strangeness-exchange) diagrams and taken between the flavor-symmetric states. The flavor structure is generated in the 64-dimensional product space from the SU(3) $F$- and $D$-type couplings with the ratio $\alpha_{PV}=F/(F+D)$ and the singlet-octet mixing of the $\eta$ and $\eta'$ mesons. We use the coupling constants of the ESC16 model~\cite{Nagels:2020oqo}, listed in Table~\ref{tab:couplings}. In this model the pseudoscalar couplings are SU(3) symmetric: they follow from $f_{NN\pi}$, $\alpha_{PV}=0.365$, a universal singlet coupling, and the mixing angle. In addition, we include the $\Lambda\Lambda\pi^0$ coupling induced by $\Lambda$-$\Sigma^0$ mixing, $f_{\Lambda\Lambda\pi}=-0.0283\,f_{\Lambda\Sigma\pi}$~\cite{Rijken:1998yy}, to first order. For the meson masses we use $m_\pi=138.04$, $m_K=495.65$, $m_\eta=547.86$, and $m_{\eta'}=957.78$ MeV.

The first term in the bracket of Eq.~\eqref{eq:OME} is independent of the momenta, i.e., it is a zero-range interaction and cannot be distinguished from a contact term. For SU(3)-symmetric couplings its sum over the meson nonet has exactly the operator structure of Eq.~\eqref{eq:contact}; numerically, the deviation is $0.6\%$ and stems from the $\Lambda$-$\Sigma^0$ mixing. We therefore absorb it into the LECs and retain only the finite-range (Yukawa) part,
\begin{equation}
\label{eq:yuk}
V^{Y}_{ij}(p',p)=-\sum_{P}\frac{\mathcal{F}^{P}_{ij}\,m_P^2}{m_{\pi^+}^2}\,Q_0(p',p;m_P).
\end{equation}
No vertex form factors are introduced; the kernel is regularized solely by the cutoff in Eq.~\eqref{eq:LS}. The kernel of Model 1 is $V_1=V^{\rm ct}+V^{Y}$. Explicit SU(3) breaking thus enters through the physical baryon and meson masses and through the $\Lambda$-$\Sigma^0$ mixing in the pion coupling, whereas the remaining couplings and the contact terms are SU(3) symmetric.

We emphasize that only the coupling constants of the pseudoscalar mesons are taken from the ESC16 model. The kernel is not the ESC16 potential: its other ingredients (further meson nonets, two-meson and meson-pair exchanges, diffractive terms, and Gaussian form factors) are not included, and their short-range effects are represented by the contact terms. Accordingly, the results below are not predictions of the ESC16 model.

\begin{table}[b]
\caption{Pseudovector coupling constants $f/\sqrt{4\pi}$ of the pseudoscalar mesons in the ESC16 model~\cite{Nagels:2020oqo}, used in Eq.~\eqref{eq:yuk}.}
\label{tab:couplings}
\begin{ruledtabular}
\begin{tabular}{lrlr}
$f_{NN\pi}$ & $0.2684$ & $f_{NN\eta}$ & $0.1368$\\
$f_{\Sigma\Sigma\pi}$ & $0.1959$ & $f_{\Lambda\Lambda\eta}$ & $-0.1259$\\
$f_{\Lambda\Sigma\pi}$ & $0.1968$ & $f_{\Sigma\Sigma\eta}$ & $0.2599$\\
$f_{\Xi\Xi\pi}$ & $-0.0725$ & $f_{\Xi\Xi\eta}$ & $-0.1958$\\
$f_{\Lambda NK}$ & $-0.2681$ & $f_{NN\eta'}$ & $0.3181$\\
$f_{\Lambda\Xi K}$ & $0.0713$ & $f_{\Lambda\Lambda\eta'}$ & $0.3711$\\
$f_{\Sigma NK}$ & $0.0725$ & $f_{\Sigma\Sigma\eta'}$ & $0.2933$\\
$f_{\Sigma\Xi K}$ & $-0.2684$ & $f_{\Xi\Xi\eta'}$ & $0.3852$\\
\end{tabular}
\end{ruledtabular}
\end{table}

\subsection{Coupling to a bare six-quark state}
\label{sec:sixq}
In Model 2 we allow, in addition, for a compact six-quark configuration with the quantum numbers of the $H$ dibaryon. It is represented by a bare state of mass $M_0$ in the flavor-singlet channel that couples to the baryon-baryon channels through an energy-independent vertex. This adds the $s$-channel term
\begin{equation}
\label{eq:sixq}
V^{6q}_{ij}(\sqrt{s})=P^{1}_{ij}\,\frac{g^2}{\sqrt{s}-M_0}
\end{equation}
to the kernel, so that the complete interaction of Model 2 reads
\begin{equation}
\label{eq:vtot}
V_2(\sqrt{s})=V^{Y}+V^{\rm ct}+V^{6q}(\sqrt{s}).
\end{equation}
It consists of the finite-range hadronic interaction, of the nonresonant short-range interaction, and of the resonant short-range interaction. Since $P^{1}$ projects on a single state $|1\rangle$, the last term is separable and equivalent to an energy-dependent singlet LEC, $C^{1}\to C^{1}+g^2/(\sqrt{s}-M_0)$. The coupling $g^2$ has the dimension of an inverse energy, and for $g^2\to0$ the six-quark state decouples from the two-baryon continuum. The $H$ dibaryon was treated as a compact multiquark state, without coupling to the two-baryon channels, in the chiral extrapolation of Ref.~\cite{Shanahan:2011su}. An effective field theory in which a bare $H$ field is coupled to the flavor-singlet two-baryon state, in addition to contact interactions in the $\bm{1}$, $\bm{8}_s$, and $\bm{27}$ representations, was used in Ref.~\cite{Yamaguchi:2016kxa} to study the quark-mass dependence of the $H$ dibaryon in $\Lambda\Lambda$ scattering; the short-range part of Model 2 has the same structure.

Two questions of double counting arise in Eq.~\eqref{eq:vtot}. First, the zero-range part of the meson exchange has the operator structure of the contact terms; it is not counted twice, because only the Yukawa part, Eq.~\eqref{eq:yuk}, is retained. Second, the pole term and the singlet contact term overlap. Far from $M_0$ the pole term varies slowly with the energy, and its value at a reference energy $\sqrt{s_0}$ can be shifted into the contact term, $C^{1}\to C^{1}+g^2/(\sqrt{s_0}-M_0)$; only the energy dependence in the vicinity of $M_0$ distinguishes the two terms. The separation of the short-range interaction into a nonresonant and a resonant part is therefore not unique. It depends on the cutoff and on the form assumed for the two terms. Neither term is fixed beforehand: $C^{1}$, $M_0$, and $g^2$ are determined simultaneously from the same input. The simultaneous fit allows the overlap between the contact and bare-state contributions to be accommodated phenomenologically, although their separation remains scheme dependent; the overlap shows up as a correlation among these parameters (Sec.~\ref{sec:modelB}). The individual values of $M_0$, $g^2$, and $C^{1}$ should therefore not be given a physical meaning by themselves, in contrast to the fitted observables and the pole positions.

For the same reason the bare state has to be distinguished from a Castillejo-Dalitz-Dyson (CDD) pole~\cite{Castillejo:1955ed}. The bare state is a pole of the kernel at $\sqrt{s}=M_0$, and $M_0$ is a parameter of the model. A CDD pole is a pole of the $D$ function in the $N/D$ representation, i.e., of the inverse amplitude, and thus a property of the on-shell amplitude; in a single-channel problem it corresponds to a zero of the amplitude. The two are related but do not coincide: for a single channel with the kernel $V=C^{1}+g^2/(\sqrt{s}-M_0)$ one has $T^{-1}=V^{-1}-G$, so that the pole of $T^{-1}$ is located at $\sqrt{s}=M_0-g^2/C^{1}$, where $V$ vanishes, and not at $M_0$; in the coupled-channel problem with meson exchange the zero is shifted further. Moreover, in a coupled-channel problem a zero of an individual element of the amplitude, such as the elastic $\Lambda\Lambda$ amplitude, is not identical with a CDD pole of the multichannel amplitude. In the following, the term bare state refers to the pole of the kernel, and a zero of the elastic $\Lambda\Lambda$ amplitude that is caused by the pole term is called a CDD-type zero. What matters for the present purpose is common to both descriptions: the pole term introduces an energy dependence, and thereby possible poles of the amplitude, that are not tied to the scattering parameters in the way they are for an energy-independent interaction.

The poles of Model 2 that originate from the bare state are the zeros of the inverse dressed propagator,
\begin{equation}
\label{eq:dressed}
D^{-1}(\sqrt{s})=\sqrt{s}-M_0-g^2\,\Sigma(\sqrt{s}),\qquad \Sigma(\sqrt{s})=\langle1|\,g\left[1-V_1\,g\right]^{-1}|1\rangle,
\end{equation}
where $g$ stands for the two-baryon propagators of Eq.~\eqref{eq:prop} including the momentum integration of Eq.~\eqref{eq:LS}, and the self-energy $\Sigma$ is evaluated on the respective sheet. The physical state is a superposition of the bare six-quark state and of the baryon-baryon channels to which it couples. To characterize its composition for a pole at $\sqrt{s_p}$ we use the elementariness
\begin{equation}
\label{eq:Z}
Z=\left[1-g^2\,\frac{d\Sigma}{d\sqrt{s}}\right]^{-1}_{\sqrt{s}=\sqrt{s_p}}
\end{equation}
and the compositeness of the individual channels. Since $V_1$ does not depend on the energy, $\Sigma$ depends on $\sqrt{s}$ only through the two-baryon propagators, and its derivative is a sum over the channels, $d\Sigma/d\sqrt{s}=\sum_i\partial\Sigma/\partial E_i$, where $E_i$ denotes the energy argument of the propagator of channel $i$. With
\begin{equation}
\label{eq:X}
X_i=-g^2\,Z\,\frac{\partial\Sigma}{\partial E_i}\bigg|_{\sqrt{s}=\sqrt{s_p}},\qquad Z+\sum_{i=1}^{6}X_i=1,
\end{equation}
the normalization of the state is divided into the bare six-quark component and the six baryon-baryon components. For a bound state $Z$ and $X_i$ are real and nonnegative and can be interpreted as probabilities~\cite{Weinberg:1965zz,Baru:2003qq,Hyodo:2013nka}: $Z\simeq1$ for a compact (elementary) state, $Z\simeq0$ for a composite of two baryons, and intermediate values for a hybrid. For a resonance they are complex. Only the sum rule of Eq.~\eqref{eq:X} survives, and $Z$ and $X_i$ cannot be interpreted strictly as probabilities~\cite{Hyodo:2013nka,Sekihara:2014kya}. We quote the complex values and use them as a qualitative measure, which is sensible as long as the imaginary parts and the cancellations among the components are small. Moreover, $Z$ and $X_i$ refer to the bare state of the present model and share its scheme dependence.

\subsection{Numerical solution and analytic continuation}
\label{sec:cont}
Equation~\eqref{eq:LS} is solved by matrix inversion on a Gauss-Legendre grid in $[0,\Lambda]$ following the method of Ref.~\cite{Haftel:1970zz}. For an open channel the pole of the propagator is subtracted,
\begin{align}
\label{eq:subtraction}
\int_0^{\Lambda}\frac{dq\,q^2}{2\pi^2}\,g_k(q)F(q)&=\int_0^{\Lambda}\frac{dq}{2\pi^2}\left[q^2g_k(q)F(q)+\frac{c_k\,k_k^2\,F(k_k)}{q^2-k_k^2}\right]\nonumber\\
&\quad-\frac{c_k\,k_k\,F(k_k)}{4\pi^2}\left[\ln\frac{\Lambda-k_k}{\Lambda+k_k}\pm i\pi\right],
\end{align}
with $c_k=2M_{k1}M_{k2}/\sqrt{s}$ and $\mathrm{Im}\,k_k>0$, so that the on-shell momentum is added to the grid. The upper sign corresponds to the physical sheet. The continuation to the sheet on which channel $k$ is unphysical amounts to the lower sign in Eq.~\eqref{eq:subtraction}, which is equivalent to the replacement $G_k\to G_k+2i\rho_k$ in Eq.~\eqref{eq:onshell}. The $2^6$ Riemann sheets are labeled by the signs of $\mathrm{Im}\,k_k$ in the order of Eq.~\eqref{eq:channels}; e.g., $[-+++++]$ is the sheet reached from the physical region by crossing the real axis between the $\Lambda\Lambda$ and $\Xi^0n$ thresholds. Poles of the amplitude are located as zeros of $\det(1-Vg)$ on the respective sheet or, for the states that originate from the six-quark term, as zeros of Eq.~\eqref{eq:dressed}. We use the following terminology~\cite{Badalian:1981xj}. A pole on the physical sheet $[++++++]$ below the $\Lambda\Lambda$ threshold is a bound state. A pole on the sheet $[-+++++]$ with $\mathrm{Re}\sqrt{s}$ between the $\Lambda\Lambda$ and $\Xi^0n$ thresholds is directly connected to the physical region and is called a $\Xi N$ quasibound state; it appears as a resonance in $\Lambda\Lambda$ scattering. A real pole below the $\Lambda\Lambda$ threshold on $[-+++++]$ is a $\Lambda\Lambda$ virtual state. Poles on sheets that are not adjacent to the physical region at the real part of their position are shadow poles. They are not directly connected to the physical region; their influence on the physical amplitude is indirect and is expected mainly in the vicinity of the thresholds, e.g., in the cusp structure.

With $32$ grid points the results are stable to five digits. For a pure contact kernel, with or without the six-quark term, the LS solution coincides with Eq.~\eqref{eq:onshell} within $10^{-9}$, and the $S$ matrix is unitary and symmetric to better than $10^{-10}$. As a benchmark of the meson-exchange kernel we considered the $NN$ ${}^1S_0$ channel with a single contact term adjusted to $a=-23.7$ fm and obtained an effective range of about $1.9$ fm for $\Lambda=500$--$800$ MeV, compared to $0.4$--$0.6$ fm without meson exchange. The remaining deviation from the empirical value of about $2.7$ fm is expected at this order~\cite{Epelbaum:2005pn}.

The momentum-space meson-exchange potential is analytic in the on-shell momenta only in a restricted domain, which limits the region of the unphysical sheets that can be reached by the present continuation~\cite{Du:2023hlu}. Two restrictions are relevant. (i) The diagonal pion exchange in the $\Xi N$ channels has branch points at $|\mathrm{Im}\,k_{\Xi N}|=m_\pi/2$, the onset of the one-pion-exchange left-hand cut, which corresponds to $4.4$ MeV below the $\Xi N$ thresholds on the real axis. Sheets with unphysical $\Xi N$ momenta can be searched only inside this domain. (ii) In the $\Lambda\Lambda$ channel the nearest singularities are the following. In the static approximation used here the meson propagators do not depend on the energy, so that the singularities of the kernel are determined by the momenta alone: the on-shell element of a diagonal exchange of a meson of mass $m$ has a branch point at $|\mathrm{Im}\,k|=m/2$, and the half-off-shell elements, which enter through the iteration, at $|\mathrm{Im}\,k|=m$, irrespective of the mass differences between the channels. Single-pion exchange does not contribute to $\Lambda\Lambda\to\Lambda\Lambda$ in the isospin limit, but it drives the transition $\Lambda\Lambda\to\Sigma\Sigma$. Its iteration generates the two-pion-exchange left-hand cut of the $\Lambda\Lambda$ amplitude, which starts at $k_{\Lambda\Lambda}=i\,m_\pi$, i.e., $m_\pi^2/M_\Lambda=17.1$ MeV below the $\Lambda\Lambda$ threshold; this is also the position of the two-pion threshold in the crossed channel and therefore not an artifact of the static approximation. The $\Lambda$-$\Sigma^0$ mixing induces, in addition, a diagonal one-pion exchange in the $\Lambda\Lambda$ channel at second order in the mixing, with a cut that begins already at $k_{\Lambda\Lambda}=i\,m_\pi/2$, i.e., $m_\pi^2/(4M_\Lambda)=4.3$ MeV below the threshold. Its strength is suppressed by the square of the mixing coefficient, $8\times10^{-4}$. Numerically, the imaginary part that it induces in the amplitude on the real axis of the sheet $[-+++++]$ between $4.3$ and $17.1$ MeV below the threshold is at most $0.3\%$ of the real part, and switching the mixing off changes $a_{\Lambda\Lambda}$ by less than $10^{-3}$ fm and leaves the result of the search for virtual states unchanged. The next singularities, from the diagonal $\eta$ exchange and from kaon exchange, lie at $|\mathrm{Im}\,k_{\Lambda\Lambda}|\ge m_\eta/2$, more than $60$ MeV below the threshold. Poles on the sheet $[-+++++]$ are therefore considered reliable for $|\mathrm{Im}\,k_{\Lambda\Lambda}|<m_\pi$, with the understanding that beyond $|\mathrm{Im}\,k_{\Lambda\Lambda}|=m_\pi/2$ the mixing-induced cut has been crossed and that its discontinuity is negligible; for a quasibound state with $\mathrm{Re}\sqrt{s}$ more than $2$ MeV below the $\Xi^0n$ threshold these are the only restrictions, because the closed $\Xi N$ channels then remain on their physical sheet and no continuation in $k_{\Xi N}$ is needed. A treatment beyond the static approximation, in which the mass differences in the intermediate states modify the discontinuities and anomalous thresholds would have to be examined, is outside the scope of this work. All poles quoted below satisfy these conditions unless stated otherwise.

\subsection{Determination of the parameters}
In Model 1 the three LECs are determined for fixed $\Lambda$ by minimizing
\begin{equation}
\label{eq:chi2}
\chi^2=\sum_i\frac{\left(O_i^{\rm th}-O_i^{\rm input}\right)^2}{\sigma_i^2}
\end{equation}
for the ten quantities of Table~\ref{tab:input}: the $\Lambda\Lambda$ scattering length and the complex $n\Xi^0$ and $p\Xi^-$ scattering lengths in the spin-singlet channel obtained from the HAL QCD potential without Coulomb interaction~\cite{Sasaki:2019qnh,Kamiya:2021hdb}, and the $\Xi^-p\to\Lambda\Lambda$ cross sections at five $\Xi^-$ momenta between $0.41$ and $0.65$ GeV/$c$ of Ref.~\cite{Jung:2025hrx}. The value $a_{\Lambda\Lambda}=-0.78$ fm lies inside the band allowed by the analyses of Refs.~\cite{Morita:2014kza,Gasparyan:2011kg,Filikhin:2002wm,Hiyama:2010zz}. Three remarks are in order. First, the $\Xi N$ threshold input stems from lattice QCD and not from experiment; the experimental information alone is not sufficient to fix three LECs. Second, the real and imaginary parts of the scattering lengths are extracted from one and the same coupled-channel potential and are therefore correlated. Since the correlation matrix is not available, Eq.~\eqref{eq:chi2} treats them as independent. The assigned uncertainties (Table~\ref{tab:input}) are equal to or somewhat larger than the statistical uncertainties quoted in Ref.~\cite{Kamiya:2021hdb}, which are shown in the last column of Table~\ref{tab:fit}. We stress that the input values enter as constraints with these uncertainties and are not imposed exactly; in particular, the fitted $a_{\Lambda\Lambda}$ may differ from the input value. The $\chi^2$ values and the parameter errors quoted below are thus conditional on this assumption and on the form of the kernel; they should not be interpreted as full theoretical uncertainties. Third, the cross sections were not measured on free protons but were deduced from the yield of the ${}^{12}\mathrm{C}(K^-,K^+\Lambda\Lambda)$ reaction within an eikonal model~\cite{Jung:2025hrx}, and they contain all partial waves, whereas we calculate the ${}^1S_0$ contribution. The asymmetric uncertainties of the E42 cross sections reflect the variation of the extrapolated cross sections at $\pm1\sigma$ around the nominal $\Xi^-$ momentum, rather than asymmetric statistical uncertainties. To avoid double counting the momentum-spread effects, only the vertical uncertainties are used in the $\chi^2$ analysis, taking the arithmetic mean of the upper and lower uncertainties, and the calculated values are taken at the nominal momenta. In contrast to the earlier result, $4.3^{+6.3}_{-2.7}$ mb for $\Xi^-$ momenta between $0.2$ and $0.8$ GeV/$c$~\cite{Ahn:2005jz}, the new data constrain the momentum dependence. The stability of the results against the omission of individual inputs is examined in Sec.~\ref{sec:fitA}, and the sensitivity to higher partial waves in Sec.~\ref{sec:further}.

In Model 2 the bare mass $M_0$ and the coupling $g^2$ are additional parameters, and the five parameters are fitted simultaneously to the same ten quantities. The effective ranges of the HAL QCD potential are not included in these fits, because the LO kernels cannot describe the $\Lambda\Lambda$ effective range; they are compared with the predictions. In Sec.~\ref{sec:nlo} they are fitted as well, with momentum-dependent contact terms, in order to test the robustness of the results.

\begin{table}[t]
\caption{Input used in the fits and the uncertainties assigned to it. Scattering lengths are in fm, the cross sections in mb. For the cross sections the first column of numbers gives the values of Ref.~\cite{Jung:2025hrx} with their asymmetric uncertainties and the second one the symmetrized uncertainties used in Eq.~\eqref{eq:chi2}.}
\label{tab:input}
\begin{ruledtabular}
\begin{tabular}{llcc}
Quantity & Value & $\sigma_i$ & Source\\
\hline
$a_{\Lambda\Lambda}$ & $-0.78$ & $0.25$ & \cite{Kamiya:2021hdb}\\
$\mathrm{Re}\,a_{\Xi^0n}$ & $-2.07$ & $0.50$ & \cite{Kamiya:2021hdb}\\
$\mathrm{Im}\,a_{\Xi^0n}$ & $-0.14$ & $0.08$ & \cite{Kamiya:2021hdb}\\
$\mathrm{Re}\,a_{\Xi^-p}$ & $-1.22$ & $0.15$ & \cite{Kamiya:2021hdb}\\
$\mathrm{Im}\,a_{\Xi^-p}$ & $-1.57$ & $0.40$ & \cite{Kamiya:2021hdb}\\
$\sigma(\Xi^-p\to\Lambda\Lambda)$, $p_{\rm lab}=0.41$ GeV/$c$ & $2.2^{+2.5}_{-1.1}$ & $1.8$ & \cite{Jung:2025hrx}\\
$\sigma(\Xi^-p\to\Lambda\Lambda)$, $p_{\rm lab}=0.46$ GeV/$c$ & $1.2^{+2.4}_{-0.2}$ & $1.3$ & \cite{Jung:2025hrx}\\
$\sigma(\Xi^-p\to\Lambda\Lambda)$, $p_{\rm lab}=0.52$ GeV/$c$ & $1.1^{+1.2}_{-0.1}$ & $0.65$ & \cite{Jung:2025hrx}\\
$\sigma(\Xi^-p\to\Lambda\Lambda)$, $p_{\rm lab}=0.59$ GeV/$c$ & $1.0^{+0.2}_{-0.2}$ & $0.20$ & \cite{Jung:2025hrx}\\
$\sigma(\Xi^-p\to\Lambda\Lambda)$, $p_{\rm lab}=0.65$ GeV/$c$ & $1.1^{+0.3}_{-0.03}$ & $0.165$ & \cite{Jung:2025hrx}\\
\end{tabular}
\end{ruledtabular}
\end{table}
\section{Numerical results and Discussions}
\label{sec:res}
\subsection{Model 1: fit and predictions}
\label{sec:fitA}
The results of the fits for $\Lambda=600$ MeV are collected in Table~\ref{tab:fit}. Model 1 describes the ten input values with $\chi^2=11.35$ for three parameters. The LECs are $C^{27}=97.1\pm5.5$, $C^{8_s}=42\pm17$, and $C^{1}=34.0\pm1.4$ GeV$^{-2}$, with the correlation coefficients $\rho(C^{27},C^{8_s})=-0.46$, $\rho(C^{27},C^{1})=0.67$, and $\rho(C^{8_s},C^{1})=-0.75$. All three are repulsive: the Yukawa part of the meson exchange is attractive, and the contact terms, which also contain the zero-range part of the exchange, provide the short-range repulsion. The singlet LEC is well determined, whereas $C^{8_s}$ is only weakly constrained. The $\Lambda\Lambda$ scattering length, $a_{\Lambda\Lambda}=-0.67$ fm, lies inside the band of Ref.~\cite{Morita:2014kza}. The $\Xi N$ scattering lengths are somewhat smaller in magnitude than the lattice values; $\mathrm{Re}\,a_{\Xi^-p}=-0.94$ fm is $1.9$ standard deviations from the input and $\mathrm{Re}\,a_{\Xi^0n}=-1.55$ fm $1.0$ standard deviation. The scattering lengths and the cross sections contribute about equally to $\chi^2$ ($5.7$ and $5.6$). The calculated ${}^1S_0$ cross section decreases from $1.63$ mb at $0.41$ GeV/$c$ to $0.73$ mb at $0.65$ GeV/$c$, whereas the data are flat between $0.46$ and $0.65$ GeV/$c$; the point at $0.65$ GeV/$c$ is underpredicted by $2.3$ standard deviations.

There is a mild tension between the two kinds of input. A fit to the five scattering lengths alone is very good, $\chi^2=1.3$, but its predicted cross sections, $1.03$--$0.51$ mb, are below the data at the higher momenta; including the cross sections reduces the $\Lambda\Lambda$ attraction from $a_{\Lambda\Lambda}=-0.95$ to $-0.67$ fm. The singlet LEC is hardly affected: in refits in which the cross sections are omitted, their uncertainties are doubled, or one of the scattering-length inputs is omitted at a time, $C^{1}$ varies only between $32.3$ and $34.9$ GeV$^{-2}$. When $\mathrm{Re}\,a_{\Xi^-p}$ is omitted, $\chi^2$ drops to $5.7$ for nine values.

A technical remark is necessary. The Yukawa part of the ESC16 exchange is strongly attractive, mainly because of the large flavor-singlet coupling, and $\chi^2$ has further minima in regions where one or more of the contact terms are attractive. In these regions deeply bound states appear, with binding energies between about $100$ MeV and more than $1$ GeV, far outside the range of validity of the approach; an example is a minimum with $\chi^2=8.4$ and a state bound by $446$ MeV. Such solutions are unphysical, and they are excluded by the existence of double-$\Lambda$ hypernuclei in any case. All solutions quoted in this work were therefore checked for bound states down to $1.8$ GeV below the $\Lambda\Lambda$ threshold, and unless stated otherwise they have none.

The quantities below the second horizontal line in Table~\ref{tab:fit} are predictions. The effective ranges, which are not fitted, come out with the correct sign and order of magnitude, $r_{\Xi^0n}=(1.0-0.5i)$ fm and $r_{\Xi^-p}=(3.0-3.5i)$ fm compared with the lattice values $(1.5-0.2i)$ fm and $(3.7-2.7i)$ fm, but $r_{\Lambda\Lambda}=2.5$ fm is far below the HAL QCD value of $5.4$ fm. We recall that the LO chiral EFT interaction also yields small values, $r_{\Lambda\Lambda}=0.3$--$0.8$ fm, and that large values are obtained only at NLO~\cite{Haidenbauer:2015zqb}. The effective ranges of the $\Xi N$ channels are obtained from the energy dependence of $k\cot\delta$ within about $1$ MeV above the respective threshold; since the $\Xi^-p$ threshold opens only $5.6$ MeV above the $\Xi^0n$ threshold, they depend on this choice at the level of a few tenths of a fm. The $I=1$ scattering length is weakly repulsive, $a_{\Xi^0p}=0.16$ fm, of the same sign as in chiral EFT ($0.31$--$0.39$ fm at NLO~\cite{Haidenbauer:2015zqb}). The predicted ${}^1S_0$ part of the $\Xi^-p$ elastic cross section at $500$ MeV/$c$, $3.8$ mb, is well below the experimental upper limit of $24$ mb~\cite{Ahn:2005jz}.

\begin{table*}[t]
\caption{Parameters and results for $\Lambda=600$ MeV. Model 1: SU(3) contact terms plus the Yukawa part of the pseudoscalar-meson exchange with ESC16 couplings. Model 2: Model 1 plus a bare six-quark state with mass $M_0$ and coupling $g^2$, Eq.~\eqref{eq:sixq}; the five parameters are fitted simultaneously, and the solution shown is the minimum with the six-quark state between the $\Lambda\Lambda$ and $\Xi^0n$ thresholds (Sec.~\ref{sec:modelB}). LECs are in GeV$^{-2}$, $g^2$ in GeV$^{-1}$, masses and widths in MeV, scattering lengths and effective ranges in fm, and cross sections in mb; the $\Xi^-p$ cross sections are the ${}^1S_0$ contributions at the indicated $\Xi^-$ laboratory momenta (in GeV/$c$). The uncertainties are those of the linearized fit; for $M_0$ and $g^2$, which are strongly correlated, see the text. The elementariness $Z$ is defined in Eq.~\eqref{eq:Z}. The quantities below the second horizontal line are predictions. The last column shows the values from the HAL QCD potential~\cite{Kamiya:2021hdb} or from experiment~\cite{Jung:2025hrx,Ahn:2005jz}.}
\label{tab:fit}
\footnotesize
\begin{ruledtabular}
\begin{tabular}{lccc}
 & Model 1 & Model 2 & Reference\\
\hline
$C^{27}$ & $97.1\pm5.5$ & $96.3\pm6.9$ & \\
$C^{8_s}$ & $42\pm17$ & $42\pm50$ & \\
$C^{1}$ & $34.0\pm1.4$ & $31.4\pm2.6$ & \\
$M_0$ & & $2242.8$ & \\
$g^2$ & & $0.041$ & \\
$\chi^2/N_{\rm input}$ & $11.35/10$ & $9.35/10$ & \\
Pole on $[-+++++]$ & none & $\sqrt{s}=2240.2-0.49i$ & \\
$Z$ & & $0.95-0.03i$ & \\
$a_{\Lambda\Lambda}$ & $-0.67$ & $-0.87$ & $-0.78(22)$\\
$a_{\Xi^0n}$ & $-1.55-0.20i$ & $-1.41-0.14i$ & $-2.07(39)-0.14(8)i$\\
$a_{\Xi^-p}$ & $-0.94-1.28i$ & $-0.94-1.33i$ & $-1.22(13)-1.57(35)i$\\
\hline
$r_{\Lambda\Lambda}$ & $2.46$ & $0.34$ & $5.4(8)$\\
$r_{\Xi^0n}$ & $1.03-0.49i$ & $-0.41-0.63i$ & $1.5(3)-0.2(0)i$\\
$r_{\Xi^-p}$ & $2.95-3.49i$ & $2.06-3.49i$ & $3.7(3)-2.7(2)i$\\
$a_{\Xi^0p}$ $(I=1)$ & $0.16$ & $0.16$ & \\
$\sigma(\Xi^-p\to\Xi^-p)$, $0.50$ & $3.8$ & $4.2$ & $<24$\\
$\sigma(\Xi^-p\to\Xi^0n)$, $0.50$ & $4.4$ & $4.8$ & \\
\end{tabular}
\end{ruledtabular}
\end{table*}

\subsection{Phase shift and cross sections}
\begin{figure*}[t]
\includegraphics[width=0.95\textwidth]{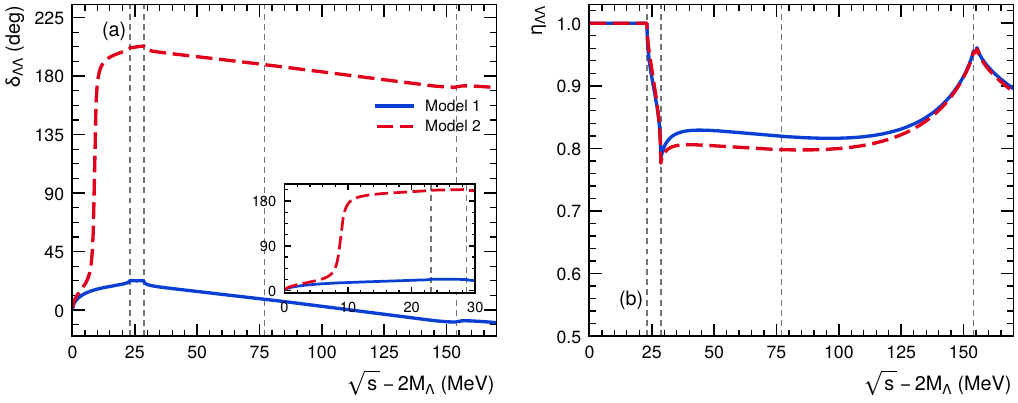}
\caption{(a) $\Lambda\Lambda$ ${}^1S_0$ phase shift and (b) inelasticity $\eta_{\Lambda\Lambda}=|S_{\Lambda\Lambda,\Lambda\Lambda}|$ as functions of the excess energy for Model 1 (solid) and Model 2 (dashed) of Table~\ref{tab:fit}, for $\Lambda=600$ MeV. The vertical dotted lines indicate the $\Xi^0n$, $\Xi^-p$, $\Sigma^0\Lambda$, and $\Sigma\Sigma$ thresholds; the inset in (a) enlarges the region between the $\Lambda\Lambda$ and $\Xi N$ thresholds.}
\label{fig:phase}
\end{figure*}

\begin{figure*}[t]
\includegraphics[width=0.95\textwidth]{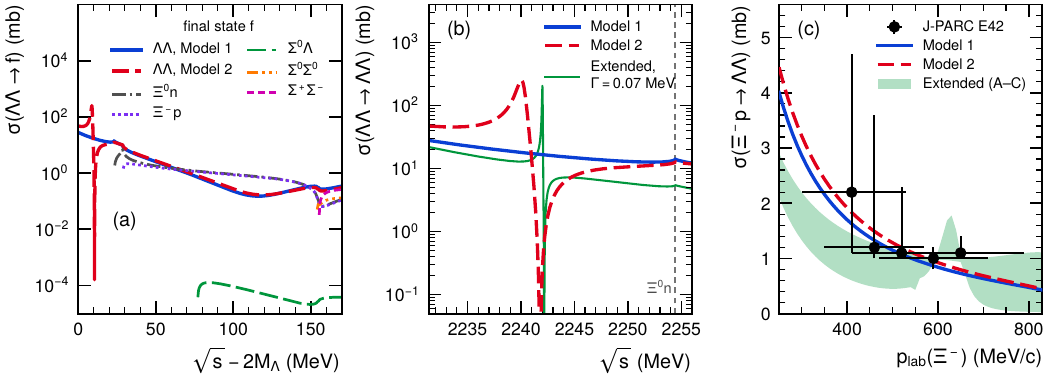}
\caption{(a) ${}^1S_0$ cross sections for $\Lambda\Lambda$ elastic scattering in Model 1 (solid) and Model 2 (dashed) and for the transitions to the other channels in Model 1, as functions of the excess energy. (b) $\Lambda\Lambda$ elastic cross section between the $\Lambda\Lambda$ and $\Xi N$ thresholds on an enlarged scale; the thin solid line is the extended Model 2 of Sec.~\ref{sec:nlo} with a width of $0.07$ MeV, and the vertical dotted line indicates the $\Xi^0n$ threshold. (c) ${}^1S_0$ contribution to the $\Xi^-p\to\Lambda\Lambda$ cross section as a function of the $\Xi^-$ laboratory momentum, compared with the cross sections of Ref.~\cite{Jung:2025hrx} (full circles), which include all partial waves; the horizontal bars indicate the momentum range of each data point. The band shows the range covered by the three extended fits of Sec.~\ref{sec:nlo}.}
\label{fig:xsec}
\end{figure*}

The $\Lambda\Lambda$ phase shift and inelasticity are displayed in Fig.~\ref{fig:phase}. In Model 1 the phase shift rises from threshold as dictated by the scattering length, reaches a maximum of $23^\circ$ at the $\Xi N$ thresholds, where it exhibits cusps, and decreases afterwards. No rapid passage through $90^\circ$ occurs, i.e., there is no resonance signal. Right above the $\Xi N$ thresholds the inelasticity drops to $0.78$. In Model 2, which is discussed in Sec.~\ref{sec:modelB}, the phase shift jumps by $180^\circ$ within about $2$ MeV at the position of the narrow state, $8.8$ MeV above the $\Lambda\Lambda$ threshold, and follows the pattern of Model 1 otherwise; the inelasticities of the two models are nearly the same.

The cross sections are shown in Fig.~\ref{fig:xsec}. At threshold $\sigma(\Lambda\Lambda\to\Lambda\Lambda)\to2\pi a_{\Lambda\Lambda}^2=28$ mb in Model 1, and at an excess energy of $40$ MeV it has dropped to $4$ mb. The transition $\Lambda\Lambda\to\Xi^0n$ sets in at $23.1$ MeV and reaches $7$ mb at the $\Xi^-p$ threshold, forming a pronounced cusp; $\Lambda\Lambda\to\Sigma\Sigma$, which opens at $154$ MeV, stays below $0.3$ mb. The isospin-forbidden transition $\Lambda\Lambda\to\Sigma^0\Lambda$ is induced by the threshold splittings and by the $\Lambda$-$\Sigma^0$ mixing in the pion-exchange kernel and is of the order of $10^{-4}$ mb; electromagnetic contributions, which are not included here, may be larger. Figure~\ref{fig:xsec}(c) compares the calculated $\Xi^-p\to\Lambda\Lambda$ cross sections with the data. Both models pass through the data up to $0.59$ GeV/$c$ and fall below the point at $0.65$ GeV/$c$; the cross section of Model 2 is larger by about $10\%$.

The two models differ visibly only in the $\Lambda\Lambda$ elastic cross section between the $\Lambda\Lambda$ and $\Xi N$ thresholds [Fig.~\ref{fig:xsec}(b)]. In Model 1 it decreases smoothly from $28$ mb at threshold to about $13$ mb at the $\Xi^0n$ threshold. In Model 2 the threshold value is $47$ mb, and the narrow state discussed in Sec.~\ref{sec:modelB} produces an asymmetric structure: the cross section rises to the unitarity limit, $2\pi/k_{\Lambda\Lambda}^2=250$ mb, at $2240.0$ MeV and drops to zero at $2241.8$ MeV, where the phase shift passes through $180^\circ$; towards the $\Xi N$ thresholds the two models approach each other, and above them they practically coincide. A maximum followed by a zero is the pattern expected for a narrow resonance that interferes with an attractive nonresonant background, here with a phase shift of about $16^\circ$. The whole structure extends over about $3$ MeV, so that with an energy resolution much worse than $1$ MeV the maximum and the minimum largely average out.

\subsection{Model 1: pole structure}
\label{sec:prox}
Model 1 has no bound state below the $\Lambda\Lambda$ threshold and no pole on a sheet adjacent to the physical region between the $\Lambda\Lambda$ threshold and $2420$ MeV, inside the domain where the continuation is reliable (Sec.~\ref{sec:cont}). All sheets adjacent to the physical region were searched. On the real axis of the sheet $[-+++++]$ the determinant has no zero between the $\Lambda\Lambda$ threshold and the branch point of the two-pion-exchange left-hand cut at $-17.1$ MeV, so that a $\Lambda\Lambda$ virtual state cannot be identified. This is in line with the effective-range expansion, according to which a virtual state is located at $k=-i\kappa$ with $\kappa=[\sqrt{1-2r/a}-1]/r$: with the values of Model 1 this gives $-21$ MeV, beyond the onset of the cut, whereas with the HAL QCD values and uncertainties of $a_{\Lambda\Lambda}$ and $r_{\Lambda\Lambda}$ one obtains $-9.8^{+2.8}_{-5.0}$ MeV. Close to the $\Xi N$ thresholds the only pole is a shadow pole on the sheet $[-+-+++]$, where the $\Xi^0n$ channel is physical and the $\Xi^-p$ channel unphysical, at $(2256.6-1.6i)$ MeV, near the boundary of the domain accessible to the continuation; it is not directly connected to the physical region, and its influence is expected mainly in the cusp structure at the $\Xi N$ thresholds. The absence of a bound $H$ dibaryon and of a quasibound state below the $\Xi N$ threshold agrees with what is found for the HAL QCD potential~\cite{Sasaki:2019qnh,Kamiya:2021hdb}.

\emph{Isospin-1 sector.} The six-channel calculation in the particle basis contains the isospin $I=0$, $1$, and $2$ components of the ${}^1S_0$ interaction, so that a pole of any isospin would show up in the search described above. To examine the $I=1$ sector separately, we solved the LS equation for the charge $+1$ channels $\Xi^0p$, $\Sigma^+\Lambda$, and $\Sigma^+\Sigma^0$ with the same LECs. Only $C^{27}$ and $C^{8_s}$ contribute there, and the six-quark term, being a flavor singlet, is absent, so that Models 1 and 2 differ only through the values of these LECs. The interaction is weakly repulsive: $a_{\Xi^0p}=0.16$ fm, and the phase shift stays between $-1^\circ$ and $-3^\circ$ up to $40$ MeV above the $\Xi^0p$ threshold. There is no bound state and no resonance on a sheet adjacent to the physical region above the $\Xi^0p$ threshold. On the sheet with an unphysical $\Xi^0p$ momentum the continuation is restricted by the one-pion-exchange cut to $4.4$ MeV below the threshold [restriction (i) of Sec.~\ref{sec:cont}]; within this domain there is no virtual state. Beyond it the cut has been crossed, the determinant acquires an imaginary part of about one third of its real part, and no statement can be made with the present method. The absence of a pole close to the threshold follows, independently of the continuation, from the amplitude in the physical region: with $|a_{\Xi^0p}|=0.16$ fm the pole of the scattering-length approximation would lie at $|k|=1/|a|\simeq6$ fm$^{-1}$, far from the threshold. The $I=1$, ${}^1S_0$ sector therefore plays no role for the questions addressed here.

\emph{Region of the $\Sigma^0\Lambda$ and $\Sigma\Sigma$ thresholds.} The $\Sigma^0\Lambda$ and $\Sigma\Sigma$ channels must be included because the SU(3) combinations contain them (the flavor singlet, to which the six-quark state couples, consists of $\Lambda\Lambda$, $\Xi N$, and $\Sigma\Sigma$ with weights $1/8$, $1/2$, and $3/8$, see Appendix~\ref{app:su3}) and because they act as closed channels at lower energies. The input, however, constrains the amplitude only up to $\sqrt{s}=2322$ MeV, the highest energy of the cross-section data, which is the reason why this work concentrates on the $\Lambda\Lambda$ and $\Xi N$ channels. For completeness we summarize what the LO models give at the higher thresholds; the numbers refer to Model 1, and those of Model 2 are practically the same. There is no pole on a sheet adjacent to the physical region near any of them. The $\Sigma^0\Lambda$ threshold corresponds to $p_{\rm lab}=0.57$ GeV/$c$ and thus lies inside the measured range, but it is practically invisible: the channel has isospin one and is connected to $\Lambda\Lambda$ only by isospin breaking, $\sigma(\Xi^-p\to\Lambda\Lambda)$ passes smoothly through it ($0.92$ mb at $0.1$ MeV below and above), the speed of the $\Lambda\Lambda$ amplitude (Sec.~\ref{sec:speed}) stays at $0.0033$ MeV$^{-1}$, and only the $\Xi^-p$ elastic cross section shows a cusp, of about $2\%$. The scattering length is small, $a_{\Sigma^0\Lambda}=(-0.15-0.13i)$ fm. At the $\Sigma\Sigma$ thresholds, $154$ MeV above the $\Lambda\Lambda$ threshold ($p_{\rm lab}=0.96$ GeV/$c$), the cusps are more pronounced: the speed rises to $0.013$--$0.015$ MeV$^{-1}$ from a background of about $0.004$ MeV$^{-1}$, and $\sigma(\Xi^-p\to\Lambda\Lambda)$ falls from $0.26$ mb at $10$ MeV below to about $0.04$ mb at $3$ MeV above them. The scattering lengths, $a_{\Sigma^0\Sigma^0}=(-0.17-0.34i)$ fm and $a_{\Sigma^+\Sigma^-}=(0.27-0.58i)$ fm, are well below $1$ fm in magnitude, so that in the scattering-length approximation a pole would be at a distance of $1/(2\mu|a|^2)\gtrsim70$ MeV from the threshold, and the pure $I=2$ channel $\Sigma^+\Sigma^+$, to which only $C^{27}$ contributes, is weakly attractive without a bound state ($a=-0.79$ fm without Coulomb interaction). The only nearby singularity is a pole at $(2382.3-0.25i)$ MeV on the sheet $[------]$, which is not adjacent to the physical region at that energy; it lies $3.0$ and $4.5$ MeV below the $\Sigma^0\Sigma^0$ and $\Sigma^+\Sigma^-$ thresholds, i.e., at the boundary of the domain limited by the one-pion-exchange cut of the $\Sigma\Sigma$ channels ($3.8$ MeV), and it shows up only through the enhancement of the cusps. Since the LO interaction is used there at on-shell momenta of $k_{\Lambda\Lambda}\simeq420$ MeV, not far below the cutoff, and no data exist, we regard these features as qualitative. In the extended fits of Sec.~\ref{sec:nlo} this region is not under control: two of the three minima develop poles near the $\Sigma^0\Lambda$ threshold, which we consider artifacts.

We next ask whether Model 1 can accommodate a $\Xi N$ quasibound state at all, i.e., a pole on the sheet $[-+++++]$ between the $\Lambda\Lambda$ and $\Xi^0n$ thresholds that is generated dynamically by the baryon-baryon interaction. Fits in which the presence of such a pole is enforced either lead to solutions with bound states or, for a pole $16$ MeV below the $\Xi^0n$ threshold, give $\chi^2\simeq250$ for the ten input values. The origin of this failure becomes clear when the lattice $\Xi N$ scattering lengths are omitted from the input: the cross sections and $a_{\Lambda\Lambda}$ alone are then described with $\chi^2=1.0$ for six values by a parameter set with a pole at $(2252.3-0.8i)$ MeV and $a_{\Lambda\Lambda}=-0.78$ fm, but with $a_{\Xi^0n}=(3.4-0.8i)$ fm and $a_{\Xi^-p}=(1.2-0.7i)$ fm; other sets of similar quality have the pole deeper, e.g., at $(2238.8-3.7i)$ MeV with $a_{\Xi^0n}=(1.2-0.2i)$ fm, or have no pole at all. The measured cross sections and $a_{\Lambda\Lambda}$ therefore do not discriminate against a dynamically generated quasibound state; what excludes it is the sign of the real parts of the lattice $\Xi N$ scattering lengths, $-2.07$ and $-1.22$ fm. This is the coupled-channel analog of the familiar relation between the sign of the scattering length and the presence of a near-threshold state: in the scattering-length approximation the pole is located at $k_{\Xi N}\simeq i/a$, i.e., $\mathrm{Im}\,k_{\Xi N}=\mathrm{Re}\,a/|a|^2$, so that it lies on the sheet with physical $\Xi N$ momentum only for $\mathrm{Re}\,a>0$. 

The range of validity of this argument has to be kept in mind. It holds strictly only where the scattering-length approximation is adequate: for a pole whose distance from the threshold is small on the scale set by the range of the interaction and by the effective range, $|k_{\Xi N}|\ll1/|r|$, for a kernel without a strong energy dependence, and for a single threshold. Here the $\Xi^0n$ and $\Xi^-p$ thresholds are split by $5.6$ MeV, and a pole $14$ MeV below the $\Xi^0n$ threshold corresponds to $|k_{\Xi N}|\simeq0.6$ fm$^{-1}$, which is not small in this sense. Beyond that domain the statement is an empirical one: in all parameter sets of Model 1 and of its variants that we examined, a pole on the sheet $[-+++++]$ between the $\Lambda\Lambda$ and $\Xi^0n$ thresholds was accompanied by $\mathrm{Re}\,a_{\Xi^0n}>0$, and in a random scan of $2.8\times10^5$ sets of LECs for the pure contact kernel none of the about $6\times10^3$ sets without a bound state and with negative $a_{\Lambda\Lambda}$, $\mathrm{Re}\,a_{\Xi^0n}$, and $\mathrm{Re}\,a_{\Xi^-p}$ had such a pole. A dynamically generated quasibound state is thus excluded for the class of energy-independent hadronic kernels considered here, given the lattice scattering lengths; we do not claim that it is excluded in general. In particular, the argument does not apply to interactions with a strong energy dependence, the simplest example of which is a compact state that is weakly coupled to the baryon-baryon channels. This is the motivation for Model 2.

\subsection{Model 2: a hybrid six-quark--baryon-baryon state}
\label{sec:modelB}

In Model 2 the three LECs, the bare mass $M_0$, and the coupling $g^2$ are fitted simultaneously to the ten input values. For $g^2\to0$ the six-quark state decouples and Model 1 is recovered. To facilitate the numerical search in the presence of the bare-state term of Eq.~\eqref{eq:sixq}, we divided the parameter range of $M_0$ into intervals separated by the thresholds and the energies of the cross-section data, and searched each interval from several starting points. This partition is a numerical strategy; a singularity of the kernel at $\sqrt{s}=M_0$ does not in itself imply a singularity of the dressed amplitude or of the fit function.

\begin{table}[t]
\caption{Composition of the hybrid state of Model 2 for three values of the cutoff $\Lambda$ (in MeV): elementariness $Z$, Eq.~\eqref{eq:Z}, and channel compositeness $X_i$, Eq.~\eqref{eq:X}, evaluated at the pole; $Z+\sum_iX_i=1$. The values are complex because the state is a resonance and are not to be interpreted as probabilities.}
\label{tab:comp}
\begin{ruledtabular}
\begin{tabular}{lccc}
 & $\Lambda=500$ & $\Lambda=600$ & $\Lambda=800$\\
\hline
$Z$ & $0.963-0.017i$ & $0.951-0.025i$ & $0.934-0.045i$\\
$X_{\Lambda\Lambda}$ & $-0.014+0.005i$ & $-0.022+0.013i$ & $-0.029+0.038i$\\
$X_{\Xi^0n}$ & $0.025+0.006i$ & $0.033+0.006i$ & $0.040+0.003i$\\
$X_{\Xi^-p}$ & $0.019+0.005i$ & $0.026+0.005i$ & $0.033+0.002i$\\
$X_{\Sigma^0\Lambda}$ & $0.000$ & $0.000$ & $0.000$\\
$X_{\Sigma^0\Sigma^0}$ & $0.002+0.001i$ & $0.004+0.001i$ & $0.007+0.001i$\\
$X_{\Sigma^+\Sigma^-}$ & $0.005+0.001i$ & $0.008+0.001i$ & $0.015+0.001i$\\
\end{tabular}
\end{ruledtabular}
\end{table}

\begin{table}[t]
\caption{Statistical comparison of the two models for $\Lambda=600$ MeV: number of input values $N$, number of parameters $k$, $\chi^2$, $\chi^2$ per degree of freedom, and the information criteria $\mathrm{AIC}=\chi^2+2k$, its small-sample version $\mathrm{AICc}=\mathrm{AIC}+2k(k+1)/(N-k-1)$, and $\mathrm{BIC}=\chi^2+k\ln N$.}
\label{tab:stat}
\begin{ruledtabular}
\begin{tabular}{lcc}
 & Model 1 & Model 2\\
\hline
$N$ & $10$ & $10$\\
$k$ & $3$ & $5$\\
$\chi^2$ & $11.35$ & $9.35$\\
$\chi^2/(N-k)$ & $1.62$ & $1.87$\\
AIC & $17.35$ & $19.35$\\
AICc & $21.35$ & $34.35$\\
BIC & $18.26$ & $20.86$\\
\end{tabular}
\end{ruledtabular}
\end{table}

\begin{figure*}[t]
\includegraphics[width=0.95\textwidth]{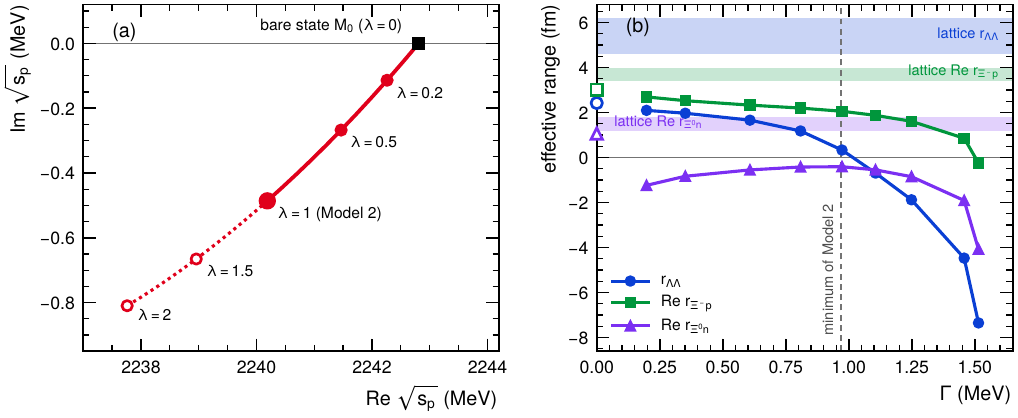}
\caption{(a) Trajectory of the pole of Model 2 on the sheet $[-+++++]$ when the coupling is scaled, $g^2\to\lambda g^2$, with the LECs and $M_0$ fixed. The square marks the bare state ($\lambda=0$) and the large full circle the pole of Model 2 ($\lambda=1$); the dotted part of the curve corresponds to $\lambda>1$. (b) Effective ranges $r_{\Lambda\Lambda}$, $\mathrm{Re}\,r_{\Xi^-p}$, and $\mathrm{Re}\,r_{\Xi^0n}$ as functions of the width of the hybrid state along the profile of Fig.~\ref{fig:map}(b), where $M_0$ and the LECs are refitted for each $g^2$. The open symbols at $\Gamma=0$ are the values of Model 1, the vertical dotted line indicates the minimum of Model 2, and the bands show the values from the HAL QCD potential~\cite{Kamiya:2021hdb} with the uncertainties assigned in Sec.~\ref{sec:nlo}.}
\label{fig:traj}
\end{figure*}

\begin{figure}[t]
\includegraphics[width=0.48\textwidth]{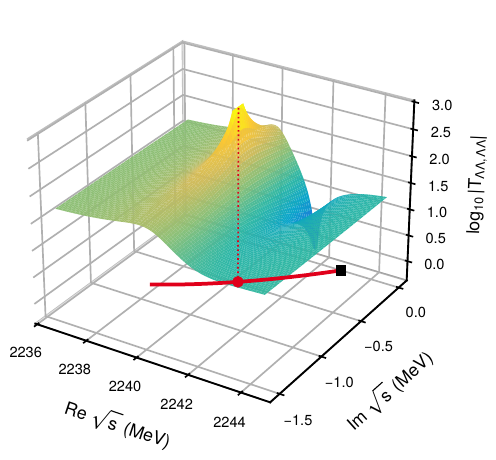}
\caption{Modulus of the elastic $\Lambda\Lambda$ amplitude of Model 2 on the sheet $[-+++++]$ in the complex $\sqrt{s}$ plane (logarithmic scale, $T$ in GeV$^{-2}$). The line in the base plane is the trajectory of Fig.~\ref{fig:traj}(a), from the bare state (square) to the pole of Model 2 (circle), whose position is indicated by the dotted vertical line.}
\label{fig:cplx}
\end{figure}

\begin{figure*}[t]
\includegraphics[width=0.95\textwidth]{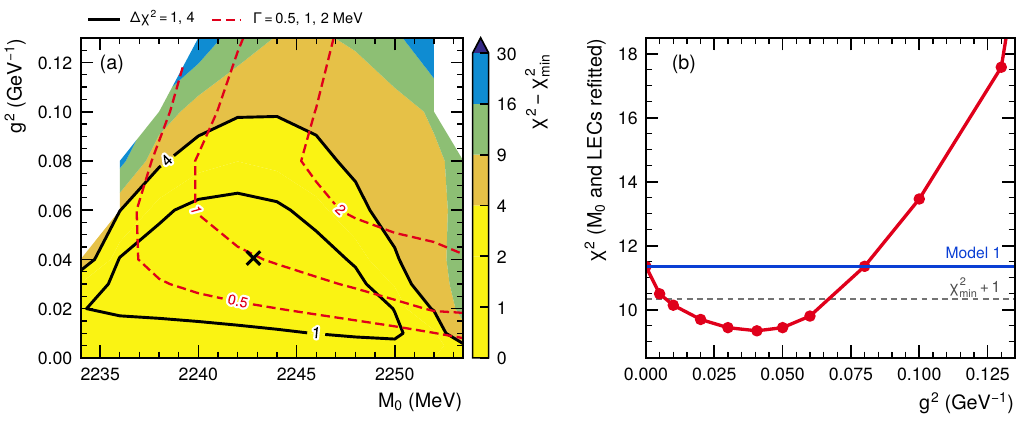}
\caption{Model 2 with the six-quark state between the $\Lambda\Lambda$ and $\Xi^0n$ thresholds. (a) $\chi^2$ relative to its minimum as a function of the bare mass $M_0$ and of the coupling $g^2$, the three LECs being refitted at each point. The solid lines are the contours $\chi^2-\chi^2_{\rm min}=1$ and $4$, the dashed lines are lines of constant width of the dressed state (in MeV), and the cross marks the minimum (Table~\ref{tab:fit}). (b) $\chi^2$ as a function of $g^2$ with $M_0$ and the LECs refitted; the horizontal lines indicate $\chi^2$ of Model 1 and $\chi^2_{\rm min}+1$.}
\label{fig:map}
\end{figure*}

\emph{The hybrid state.} With $M_0$ between the $\Lambda\Lambda$ and $\Xi^0n$ thresholds the fit converges, independently of the starting point, to a minimum at a finite coupling, $M_0=2242.8$ MeV and $g^2=0.041$ GeV$^{-1}$, with $\chi^2=9.35$ (Table~\ref{tab:fit}). The LECs differ only little from those of Model 1. The dressed six-quark state is a pole on the sheet $[-+++++]$ at $\sqrt{s}=(2240.2-0.49i)$ MeV, i.e., $8.8$ MeV above the $\Lambda\Lambda$ threshold and $14.2$ MeV below the $\Xi^0n$ threshold, with a width $\Gamma=0.97$ MeV. In the terminology of Sec.~\ref{sec:cont} it is a $\Xi N$ quasibound state, which appears as a narrow resonance in $\Lambda\Lambda$ scattering; there is no bound state and no other pole on the adjacent sheets. Through its coupling to the two-baryon continuum the bare state is shifted downwards by $2.6$ MeV and acquires its width from the decay into $\Lambda\Lambda$. Its composition is given in Table~\ref{tab:comp}. The elementariness is $Z=0.95-0.03i$, and the baryon-baryon components add up to $\sum_iX_i=0.05+0.03i$. The largest ones are those of the closed $\Xi N$ channels, $X_{\Xi^0n}+X_{\Xi^-p}\simeq0.06+0.01i$, followed by the $\Sigma\Sigma$ channels with about $0.01$; the open $\Lambda\Lambda$ channel contributes $-0.022+0.013i$, and the $\Sigma^0\Lambda$ channel, which has isospin one, is negligible. Since the state is a resonance, these numbers are complex and are not probabilities; a negative real part, as for $X_{\Lambda\Lambda}$, has no probabilistic meaning. As the imaginary parts and the cancellations among the $X_i$ are small, we read them as a qualitative indication that the state is dominated by the compact six-quark component and carries a baryon-baryon admixture of the order of $5\%$, which resides mainly in the $\Xi N$ channels. We refer to such a state as a hybrid dibaryon. Two remarks on the nomenclature and on the interpretation are in order. First, we call the state a $\Xi N$ quasibound state because of the position of its pole, below the $\Xi N$ thresholds on the sheet adjacent to the physical region; the term does not imply a molecular composition, the $\Xi N$ components carrying only about $6\%$ of the normalization. A more descriptive name is a predominantly compact $H$-like resonance below the $\Xi N$ thresholds. Second, $Z\simeq0.95$ states that the bare-state component dominates in the present model. It is not a model-independent probability of a six-quark configuration: the scattering input cannot tell whether the bare state represents a genuine six-quark configuration or another compact degree of freedom that has been eliminated from the baryon-baryon space, since any of these leads to the same energy dependence of the short-range interaction. Although the admixture is small, it is essential, since it is the coupling to the baryon-baryon channels that makes the state visible in $\Lambda\Lambda$ scattering and determines its width.

The origin of the pole is made explicit by scaling the coupling, $g^2\to\lambda g^2$, with the LECs and $M_0$ kept at their values in Model 2 [Fig.~\ref{fig:traj}(a)]. For $\lambda=0$ the bare state is located on the real axis at $M_0$ and is decoupled, and the baryon-baryon amplitude, which is then of the type of Model 1, has no pole on the adjacent sheets. With increasing $\lambda$ the pole moves continuously into the lower half plane of the sheet $[-+++++]$ and towards lower masses, nearly linearly in $\lambda$: it is found at $(2242.3-0.11i)$ MeV for $\lambda=0.2$, at $(2241.5-0.27i)$ MeV for $\lambda=0.5$, at the position quoted above for $\lambda=1$, and at $(2237.8-0.81i)$ MeV for $\lambda=2$, where $Z=0.93-0.05i$. The pole of Model 2 is thus the continuation of the bare six-quark state. It is not generated by the baryon-baryon interaction, and there is no pole of hadronic origin in this region with which it could mix. Figure~\ref{fig:cplx} displays the modulus of the elastic $\Lambda\Lambda$ amplitude on the sheet $[-+++++]$ over the complex energy plane. The pole is isolated; the ridge that extends from it to the real axis is the maximum of the cross section in Fig.~\ref{fig:xsec}(b), and the adjacent depression marks the zero of the amplitude on the real axis.

The most important property of this solution is that $a_{\Lambda\Lambda}$ and the real parts of the $\Xi N$ scattering lengths remain negative, $a_{\Lambda\Lambda}=-0.87$ fm, $\mathrm{Re}\,a_{\Xi^0n}=-1.41$ fm, and $\mathrm{Re}\,a_{\Xi^-p}=-0.94$ fm. An $H$-like pole below the $\Xi N$ thresholds thus coexists with scattering lengths of the sign found in lattice QCD, which we did not find possible for a dynamically generated state (Sec.~\ref{sec:prox}). The amplitude has a zero at $2241.8$ MeV, between the pole and the bare mass [Fig.~\ref{fig:xsec}(b)]. This zero represents a CDD-type zero of the elastic $\Lambda\Lambda$ amplitude (Sec.~\ref{sec:sixq}), associated with the interference between the bare six-quark state and the hadronic background. Compared with Model 1, $a_{\Lambda\Lambda}$ moves closer to the input value and the cross sections increase by about $10\%$, which lowers their contribution to $\chi^2$ from $5.6$ to $3.6$, while the description of the $\Xi N$ scattering lengths is unchanged.

The statistical significance of the six-quark term is modest (Table~\ref{tab:stat}). The improvement is $\Delta\chi^2=-2.0$ for two additional parameters; $\chi^2$ per degree of freedom increases from $1.62$ to $1.87$, and the information criteria AIC and BIC are lower for Model 1 by $2.0$ and $2.6$ units, respectively, and the small-sample criterion AICc by $13$ units. Model 2 is therefore not statistically superior to Model 1, and we do not claim that it is; with ten input values these measures are indicative only. Moreover, the comparison of the two models is not a regular one: for $g^2=0$ the bare mass $M_0$ is not identified, so that $\Delta\chi^2$ between the models does not follow a $\chi^2$ distribution with two degrees of freedom. It should also be recalled that the lattice results are treated as uncorrelated and that the cross-section data contain higher partial waves (Sec.~\ref{sec:further}). The parameters $M_0$ and $g^2$ are strongly correlated (correlation coefficient $-0.95$), and both are correlated with $C^{8_s}$ ($-0.94$ and $0.92$), so that the linearized uncertainties, $\pm42$ MeV and $\pm0.09$ GeV$^{-1}$, are not meaningful. The correlation of $C^{1}$ with $M_0$ and $g^2$, which reflects the overlap between the singlet contact term and the pole term (Sec.~\ref{sec:sixq}), is moderate ($-0.47$ and $0.23$). The dependence of $\chi^2$ on the two parameters is shown in Fig.~\ref{fig:map}. From the profile in Fig.~\ref{fig:map}(b), in which $M_0$ and the LECs are refitted for fixed $g^2$, we obtain $g^2=0.041^{+0.026}_{-0.034}$ GeV$^{-1}$ for $\Delta\chi^2=1$; the decoupled case, $g^2=0$, is disfavored by two units of $\chi^2$ only. Within $\Delta\chi^2=1$ of the minimum the pole is located between $2233$ and $2250$ MeV, its width is between $0.2$ and $1.7$ MeV, and $\mathrm{Re}\,Z\ge0.91$; within $\Delta\chi^2=4$ the width does not exceed $2.6$ MeV and $\mathrm{Re}\,Z\ge0.86$. The limits on the width were obtained from fits in which the width is imposed as a constraint and all five parameters are varied. For $g^2\gtrsim0.1$ GeV$^{-1}$ the fits deteriorate quickly, because the growing baryon-baryon component drives $\mathrm{Re}\,a_{\Xi^0n}$ towards zero. These intervals are conditional on the presence of the state. The present input therefore does not establish the existence of the hybrid state, but it is compatible with it. The result is to be read as a constraint on the form in which such a state can exist and not as evidence for it: if it exists between the thresholds, it is narrow and dominantly compact.

\emph{Uncertainty of the mass.} The mass of the hybrid state is only loosely determined by the input. In a profile in which $M_0$ is kept fixed and the LECs and $g^2$ are refitted, $\Delta\chi^2=1$ is reached for pole masses of $2233.1$ and $2250.4$ MeV, i.e., $M_H=2240^{+10}_{-7}$ MeV. Towards both ends of this interval the state becomes narrower, at the lower end because the $\Lambda\Lambda$ phase space closes and at the upper end because a smaller coupling is preferred: the solutions with the pole at $(2233.5-0.12i)$ and $(2250.0-0.20i)$ MeV have $g^2=0.024$ and $0.010$ GeV$^{-1}$, $\mathrm{Re}\,Z=0.99$ and $0.96$, and $\chi^2=10.2$ and $10.3$, and their scattering lengths and cross sections differ from those of the minimum by less than the uncertainties of the input. Moreover, $\Delta\chi^2$ cannot exceed $2.0$, the value of the decoupled limit $g^2\to0$, which can be reached for any $M_0$; at the level $\Delta\chi^2=4$ the mass is therefore not constrained at all between the thresholds. To this the dependence on the cutoff ($2236$--$2244$ MeV for $\Lambda=500$--$800$ MeV) and on the treatment of the uncertainties of the input ($2235$--$2242$ MeV; Sec.~\ref{sec:further}) has to be added. The value of $2240$ MeV is thus the position of a shallow minimum and not a prediction of the mass. What the analysis constrains is the combination of mass, width, and composition: wherever the state is located between the thresholds, it must be narrow and dominantly compact. The speed and the line shape for the solutions at the two ends of the interval are shown in Secs.~\ref{sec:speed} and \ref{sec:spec}.

\emph{Other minima.} Lower values of $\chi^2$ are found in other regions, but none of them corresponds to an acceptable solution. (i) If the six-quark state is pushed below the $\Lambda\Lambda$ threshold by a stronger coupling, $g^2=0.2$--$0.4$ GeV$^{-1}$, it becomes a bound state, and $\chi^2=6.3$--$7.3$ is reached for binding energies of $21$--$23$ MeV, which are excluded by the Nagara event~\cite{Takahashi:2001nm}. For binding energies below $7$ MeV, $\chi^2=9.7$--$10.5$, not better than the hybrid resonance, and the predicted $\Lambda\Lambda$ effective range is $-8$ to $-30$ fm, in conflict with the HAL QCD value and with the analysis of the $\Lambda\Lambda$ correlation function, which in the case that leads to the band of $a_{\Lambda\Lambda}$ quoted above constrains the effective range to $3.5$--$7$ fm~\cite{Morita:2014kza}. In these solutions $a_{\Lambda\Lambda}$ remains negative although a bound state exists; within the present model this coexistence is associated with the strong energy dependence introduced by the bare-state term. (ii) With $M_0$ between the $\Xi^0n$ and $\Xi^-p$ thresholds the fit runs to the $\Xi^-p$ threshold with a vanishing coupling ($\chi^2=9.2$) and produces $r_{\Xi^-p}\simeq-50$ fm. (iii) If $M_0$ is placed directly below the lowest or above the highest energy of the cross-section data, the pole term can mimic their flat momentum dependence: $\chi^2=7.9$ for $M_0\simeq2285$ MeV and $\chi^2=2.0$ for $M_0=2329$ MeV, the latter with a pole at $(2329-8i)$ MeV. In these fits $M_0$ and $g^2$ are not determined (uncertainties of $75$ MeV and $1.0$ GeV$^{-1}$ in the second case), and the cross section is predicted to vanish near $0.74$ GeV/$c$. Whether these minima are artifacts of placing a singularity next to the edge of the measured range or hint at a genuine structure above the $\Xi N$ thresholds cannot be decided with the present data, since the improvement rests on two or three data points and the parameters are undetermined. We do not consider them further; a measurement of the cross section at somewhat higher momenta would settle this point.

The pole term of Eq.~\eqref{eq:sixq} has a negative derivative with respect to the energy for any $M_0$. At LO, where no other energy or momentum dependence of the short-range interaction can compensate for it, it lowers the effective ranges [Fig.~\ref{fig:traj}(b)]. Along the profile of Fig.~\ref{fig:map}(b), $r_{\Lambda\Lambda}$ decreases from $2.4$ fm in the decoupled case to $0.3$ fm at the minimum and is negative for $\Gamma\gtrsim1.0$ MeV; $\mathrm{Re}\,r_{\Xi^-p}$ decreases from $3.0$ to $2.1$ fm, and $\mathrm{Re}\,r_{\Xi^0n}$, which is $1.0$ fm in Model 1, is negative for all couplings shown. The three effective ranges thus move away from the lattice values as the width grows. This is a property of the LO models and not of a compact state as such: the size of the effect is governed by the coupling, and it can be compensated by momentum-dependent contact terms, as shown in Sec.~\ref{sec:nlo}. Nevertheless, among the quantities considered here the effective ranges are the ones most sensitive to a compact component.

\subsection{Speed plots and Argand diagram}
\label{sec:speed}
\begin{figure*}[t]
\includegraphics[width=0.80\textwidth]{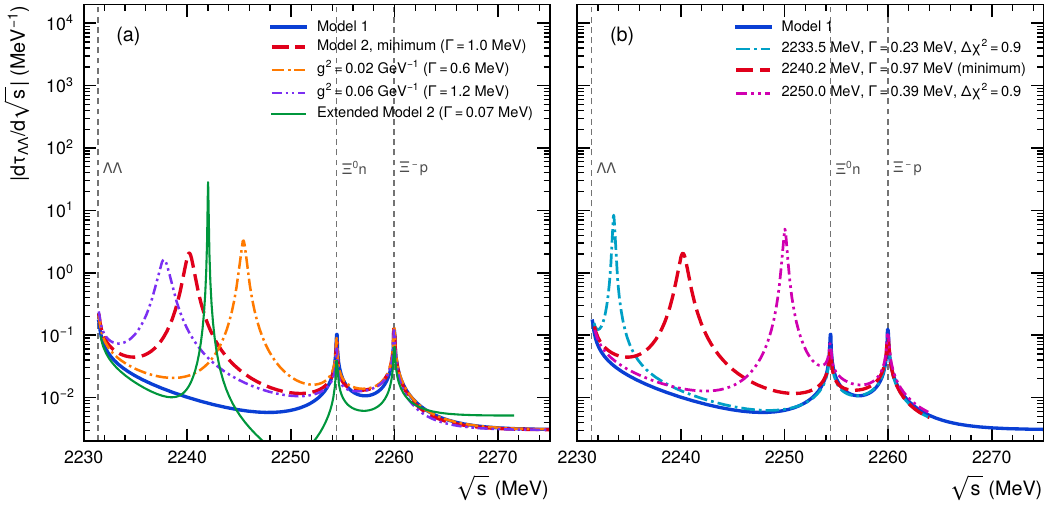}
\caption{Speed $|d\tau_{\Lambda\Lambda}/d\sqrt{s}|$ of the ${}^1S_0$ elastic $\Lambda\Lambda$ amplitude, Eq.~\eqref{eq:speed}, as a function of the invariant mass for $\Lambda=600$ MeV. (a) Model 1 (solid), Model 2 at its minimum (dashed), Model 2 with the coupling fixed at $g^2=0.02$ and $0.06$ GeV$^{-1}$, near the edges of the interval $\Delta\chi^2=1$ in $g^2$ (dash-dotted lines), and the extended Model 2 of Sec.~\ref{sec:nlo} with a width of $0.07$ MeV (thin solid line). (b) Uncertainty of the mass: Model 1 (solid), Model 2 at its minimum (dashed), and Model 2 with the bare mass fixed and the other parameters refitted such that the pole lies at $2233.5$ and $2250.0$ MeV, near the edges of the interval $\Delta\chi^2=1$ in the mass (Sec.~\ref{sec:modelB}). The vertical dotted lines indicate the thresholds.}
\label{fig:speed}
\end{figure*}

A convenient way to visualize how the hybrid state manifests itself on the real energy axis is the speed of the amplitude,
\begin{equation}
\label{eq:speed}
\mathrm{Sp}_i(\sqrt{s})=\left|\frac{d\tau_{ii}}{d\sqrt{s}}\right|,\qquad \tau_{ii}=-\rho_i\,T_{ii},
\end{equation}
where $\tau_{ii}$ is the dimensionless elastic amplitude, $S_{ii}=1+2i\tau_{ii}$. An isolated resonance produces a maximum of the speed at its mass, with a height inversely proportional to its width, whereas the opening of an $S$-wave channel gives rise to a cusp. Figure~\ref{fig:speed} shows the speed of the elastic $\Lambda\Lambda$ amplitude.

In Model 1 the speed decreases monotonically from the $\Lambda\Lambda$ threshold and displays only the cusps at the $\Xi^0n$ and $\Xi^-p$ thresholds; there is no maximum between the thresholds. In Model 2 the hybrid state produces a narrow peak, with a width given by that of the pole, on top of a background that is practically identical to Model 1, including the cusps. The position of the peak is not fixed by the input. Figure~\ref{fig:speed}(b) shows the speed for the two solutions of Sec.~\ref{sec:modelB} with the pole at $2233.5$ and $2250.0$ MeV, which describe the input nearly as well as the minimum ($\Delta\chi^2=0.85$ and $0.93$). In each case the peak is located at the pole mass, its height is approximately $2/\Gamma$ ($8.4$, $2.1$, and $5.0$ MeV$^{-1}$ for $\Gamma=0.23$, $0.97$, and $0.39$ MeV), and the background, including the cusps, is that of Model 1. Within $\Delta\chi^2=1$ the peak may thus be located anywhere between about $2233$ and $2250$ MeV. For the narrow state of the extended fits (Sec.~\ref{sec:nlo}) the peak is correspondingly higher and narrower; for $\Gamma=0.07$ MeV the speed reaches $28$ MeV$^{-1}$, compared with $2$ MeV$^{-1}$ at LO. The $\Lambda\Lambda$ channel between $2231$ and $2254$ MeV is thus the place where such a state would leave its trace, and an experimental resolution at the level of $1$ MeV is needed to observe it. We note that a maximum of the speed is not identical to a peak in a measured invariant-mass spectrum, which depends in addition on the production mechanism and on phase space; in particular, the production strength of a state with a dominant six-quark component is not determined by its coupling to the baryon-baryon channels alone. Schematic line shapes are discussed in Sec.~\ref{sec:spec}.

\begin{figure}[t]
\includegraphics[width=0.42\textwidth]{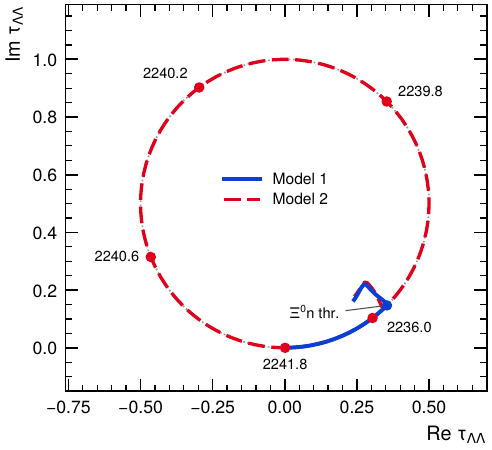}
\caption{Argand diagram of the dimensionless elastic $\Lambda\Lambda$ amplitude $\tau_{\Lambda\Lambda}$ from the $\Lambda\Lambda$ threshold to $6$ MeV above the $\Xi^-p$ threshold for Model 1 (solid) and Model 2 (dashed). The dotted circle is the unitarity circle; the numbers give $\sqrt{s}$ in MeV.}
\label{fig:argand}
\end{figure}

The same information is contained in the Argand diagram of $\tau_{\Lambda\Lambda}$ (Fig.~\ref{fig:argand}). Below the $\Xi^0n$ threshold $\Lambda\Lambda$ scattering is elastic, and the amplitude lies on the unitarity circle. In Model 1 it moves slowly along a short arc, corresponding to a phase shift that rises to $23^\circ$, turns at the $\Xi^0n$ threshold, and enters the interior of the circle when the $\Xi N$ channels open. In Model 2 it describes in addition one complete counterclockwise circle within a few MeV: it reaches the top of the circle, $\delta=90^\circ$, at $2240.1$ MeV, traverses the upper half within about $1$ MeV, and returns through the origin at $2241.8$ MeV, the zero of the amplitude, before it rejoins the path of Model 1. A full circle that passes through the origin is the picture of a narrow elastic resonance on top of a small background phase.

\subsection{Invariant-mass line shapes}
\label{sec:spec}
\begin{figure*}[t]
\includegraphics[width=0.80\textwidth]{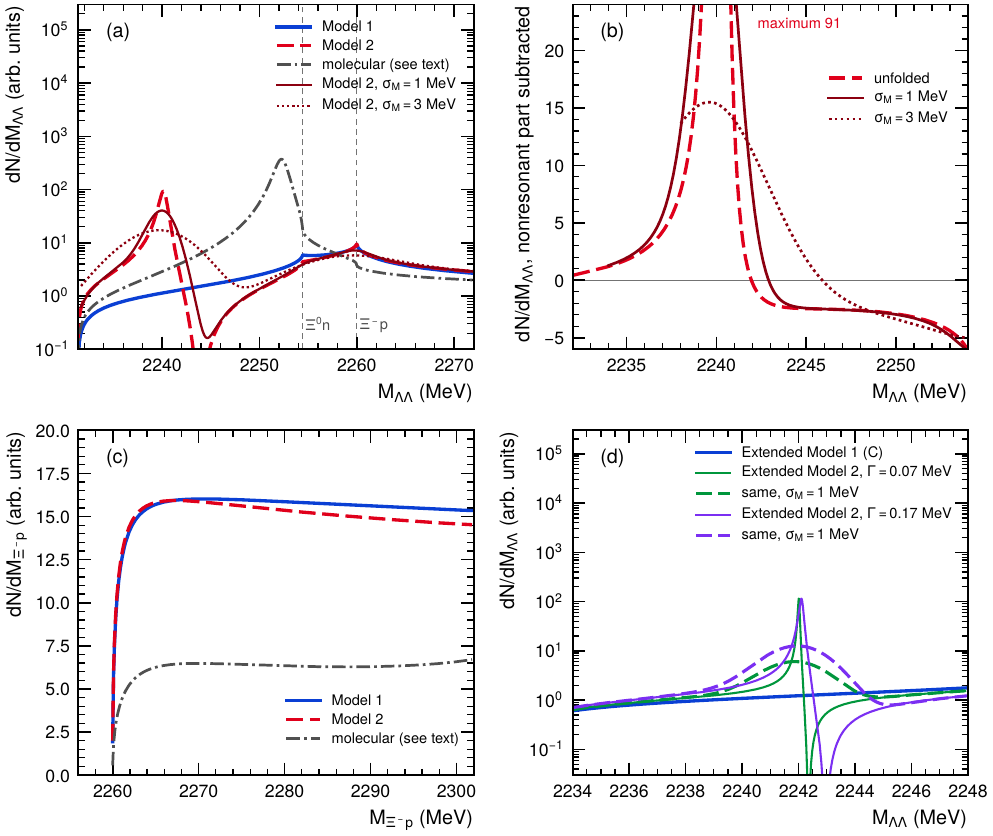}
\caption{Line shapes for a pointlike $S$-wave $\Xi^-p$ source, Eq.~\eqref{eq:prod}, in arbitrary units common to all panels. (a) $\Lambda\Lambda$ invariant-mass spectrum for Model 1 (solid), Model 2 (dashed), Model 2 folded with a Gaussian mass resolution of $\sigma_M=1$ and $3$ MeV (thin solid and dotted lines), and for a hadronic $\Xi N$ quasibound state that is not compatible with the lattice $\Xi N$ scattering lengths (dash-dotted, see text). (b) $\Lambda\Lambda$ spectrum of Model 2 after subtraction of the nonresonant contribution, i.e., the resonant term plus its interference with the nonresonant amplitude; the maximum of the unfolded curve is off scale. (c) $\Xi^-p$ invariant-mass spectrum. (d) $\Lambda\Lambda$ spectrum for the extended fits of Sec.~\ref{sec:nlo}: Model 1 (minimum C, thick solid line) and Model 2 with widths of $0.07$ and $0.17$ MeV, unfolded (thin solid lines) and folded with $\sigma_M=1$ MeV (dashed lines).}
\label{fig:spec}
\end{figure*}

To illustrate how the scenarios discussed above would appear in the $\Lambda\Lambda$ and $\Xi^-p$ invariant-mass spectra of the $(K^-,K^+)$ reaction~\cite{Ahn:2018qak,Jung:2025hrx}, we consider a schematic production model. In the two-step picture the reaction proceeds through $K^-p\to K^+\Xi^-$ followed by the interaction of the $\Xi^-$ with a second proton. We represent the first step by a pointlike $S$-wave source of $\Xi^-p$ pairs in the ${}^1S_0$ state and include the final-state interaction to all orders,
\begin{equation}
\label{eq:prod}
F_f(M)=\delta_{f,\Xi^-p}+\int_0^{\Lambda}\frac{dq\,q^2}{2\pi^2}\,T_{f,\Xi^-p}(k_f,q;M)\,g_{\Xi^-p}(q;M),\qquad
\frac{dN}{dM_f}\propto\rho_f(M)\,|F_f(M)|^2,
\end{equation}
where $M$ is the invariant mass of the pair, $k_f$ the on-shell momentum in the final channel $f$, and $T$ the half-off-shell amplitude of Eq.~\eqref{eq:LS}. Below the $\Xi^-p$ threshold the pair emitted by the source is off its mass shell, as it is for a $\Xi^-$ that interacts with a bound proton. The momentum dependence of the elementary reaction, the phase space of the $K^+$ and of the residual nucleus, Fermi motion, the other partial waves, and nuclear absorption are not included. Equation~\eqref{eq:prod} therefore gives line shapes and relative magnitudes for one and the same source, not absolute cross sections; in particular, a direct production of the six-quark component at short distances, which is not related to its coupling to the baryon-baryon channels, would add to the strength of the peak in Model 2.

\begin{figure}[t]
\includegraphics[width=0.46\textwidth]{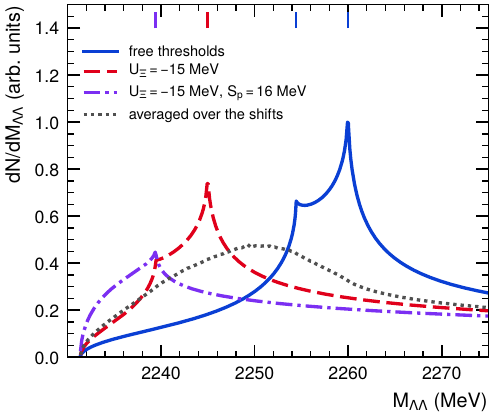}
\caption{$\Lambda\Lambda$ invariant-mass spectrum of Model 1 for a pointlike $S$-wave $\Xi^-p$ source on a linear scale (arbitrary units), and a schematic estimate of the effect of the nuclear medium. Solid line: free thresholds. Dashed line: energy of the $\Xi$ lowered by $U_\Xi=-15$ MeV in the $\Xi N$ channels. Dash-dotted line: in addition, energy of the proton lowered by the separation energy $S_p=16$ MeV, so that the $\Xi^-p$ threshold lies below the $\Lambda\Lambda$ threshold. Dotted line: average over shifts distributed uniformly between zero and these values. The ticks at the top mark the positions of the $\Xi^0n$ and $\Xi^-p$ thresholds for the first three cases.}
\label{fig:medium}
\end{figure}

\emph{$\Lambda\Lambda$ spectrum.} In Model 1 the spectrum rises smoothly from the $\Lambda\Lambda$ threshold and shows only the cusps at the $\Xi N$ thresholds [Fig.~\ref{fig:spec}(a)]. On a linear scale these cusps are a prominent structure (Fig.~\ref{fig:medium}): for the $\Xi^-p$ source the spectrum has its maximum at the $\Xi^-p$ threshold, where it is $1.9$ times larger than the mean of the values $4$ MeV below and above, and it exceeds half of this maximum between $2254$ and $2263$ MeV. Without any pole on a sheet adjacent to the physical region, the threshold structure thus has a width of about $9$ MeV, which reflects the splitting of the two $\Xi N$ thresholds ($5.6$ MeV) and the energy dependence of the $\Xi N$ amplitudes. In Model 2 the hybrid state produces a peak at $2240.1$ MeV, where the spectrum exceeds that of Model 1 by a factor of $81$, followed by a zero at $2243.9$ MeV and by a depletion that persists up to the $\Xi^0n$ threshold. Integrated between $2236$ and $2242$ MeV the yield is $21$ times that of Model 1, and between $2242$ and $2254$ MeV it amounts to $47\%$ of it. A finite mass resolution lowers the peak, to $35$ and $15$ times the level of Model 1 for $\sigma_M=1$ and $3$ MeV, respectively, and fills the minimum, but the structure remains clearly visible. The zero of the production amplitude lies $2$ MeV above that of the elastic amplitude, since the two amplitudes have different nonresonant parts. The position of the peak follows the pole mass within the interval allowed by the fit (Sec.~\ref{sec:modelB}). For the solution with the pole at $2250.0$ MeV ($\Gamma=0.39$ MeV) the peak exceeds the spectrum of Model 1 by a factor of $38$, and by factors of $9$ and $4$ after folding with $\sigma_M=1$ and $3$ MeV; for the solution at $2233.5$ MeV ($\Gamma=0.23$ MeV) the corresponding factors are $282$, $38$, and $14$, the large unfolded value reflecting the small nonresonant spectrum close to the $\Lambda\Lambda$ threshold. A state near $2250$ MeV would thus be the most difficult one to detect.

For comparison, Fig.~\ref{fig:spec}(a) also shows the spectrum for a $\Xi N$ quasibound state of hadronic origin. We use the solution of Sec.~\ref{sec:prox} that is obtained when the lattice $\Xi N$ scattering lengths are omitted from the fit; it has a pole at $(2252.3-0.8i)$ MeV, $2$ MeV below the $\Xi^0n$ threshold, describes the cross sections and $a_{\Lambda\Lambda}$, and has $a_{\Xi^0n}=(3.4-0.8i)$ fm, in conflict with the lattice result. Because such a state couples strongly to the $\Xi N$ channels, it is excited much more strongly by a $\Xi^-p$ source than the hybrid state: its peak is 4 times higher, and it is accompanied by a reduction of the $\Xi^-p$ spectrum above threshold to about $40\%$ of that of Model 1 [Fig.~\ref{fig:spec}(c)]. The two kinds of states are thus distinguished not only by their position relative to the $\Xi N$ thresholds but also by the correlation between the $\Lambda\Lambda$ and the $\Xi^-p$ spectra.

\emph{Subtracted spectrum.} When a measured $\Lambda\Lambda$ spectrum is compared with a calculation of the nonresonant two-step process and other processes and their interference are neglected, the difference of the two does not isolate the resonance. With $F=F_H+F_{\rm nr}$ the coherent sum gives $|F_H+F_{\rm nr}|^2-|F_{\rm nr}|^2=|F_H|^2+2\,\mathrm{Re}(F_HF_{\rm nr}^*)$, i.e., the resonant term plus the interference term. We define $F_{\rm nr}$ by switching off the six-quark coupling at fixed LECs and $F_H=F-F_{\rm nr}$. The result is shown in Fig.~\ref{fig:spec}(b). The peak is practically unchanged, the subtracted spectrum changes sign at $2242.0$ MeV, and it remains negative up to the $\Xi^0n$ threshold, at the level of $2\%$--$5\%$ of the peak height, because the interference is destructive above the resonance. A narrow excess followed by a broad deficit is thus the pattern to be expected in a subtracted spectrum. As discussed in Sec.~\ref{sec:sixq}, the separation into a resonant and a nonresonant part is not unique; if Model 1 is used as the nonresonant reference, the deficit amounts to about $1\%$ of the peak height, and the pattern is the same.

\emph{Narrow state of the extended fits.} The line shapes discussed so far refer to the LO width of about $1$ MeV. If the lattice effective ranges are imposed, the width is limited to $0.1$--$0.3$ MeV (Sec.~\ref{sec:nlo}). Figure~\ref{fig:spec}(d) shows the $\Lambda\Lambda$ spectrum for the extended Model 2 based on minimum C with $\Gamma=0.07$ and $0.17$ MeV, which correspond to $\Delta\chi^2=1.5$ and $4.0$. The height of the unfolded peak, about $94$ times the nonresonant level, is nearly the same as at LO, because both the excitation of the state by the source and its width are proportional to $g^2$; what decreases with the width is the integrated strength. The zero follows the peak at a distance of $0.3$ and $0.9$ MeV. After folding with $\sigma_M=1$ MeV the maximum exceeds the nonresonant level by a factor of $5$ for $\Gamma=0.07$ MeV and $10$ for $\Gamma=0.17$ MeV, and for $\sigma_M=3$ MeV by factors of $2.3$ and $4.2$; the zero is no longer resolved. The observability of such a state is thus a matter of the mass resolution relative to the intrinsic width and of the statistics, and the signal scales roughly with $\Gamma/\sigma_M$ once $\sigma_M\gg\Gamma$. Two caveats apply. The position of the zero relative to the peak depends on the nonresonant production amplitude: it lies above the peak at LO and for minimum C, but below it for minimum B. Moreover, a momentum dependence of the source or a direct production of the compact component would change the strength of the peak and the position of the zero.

\emph{Nuclear medium.} In the $(K^-,K^+)$ reaction on a nucleus the second step takes place inside the nucleus. There the $\Xi^-$ experiences an attractive potential with a depth of about $14$ MeV~\cite{Khaustov:1999bz}, and the proton is bound, with a separation energy of $16$ MeV for the $p$ shell of ${}^{12}$C and about twice as much for the $s$ shell.  Both effects allow a $\Xi N$ pair to exist off shell, at energies below its mass threshold, inside the nucleus, whereas the two $\Lambda$ hyperons are detected outside the nucleus. Structures that are tied to the $\Xi N$ thresholds are therefore displaced towards lower values of the measured $\Lambda\Lambda$ invariant mass. A calculation of this effect requires the nuclear wave functions and the reaction dynamics and is beyond the present schematic model, but its direction and size can be estimated by shifting the energies of the $\Xi$ and of the proton in the $\Xi N$ propagators of Eq.~\eqref{eq:LS} by constants, with the interaction, the $\Lambda\Lambda$ channel, and the source unchanged (Fig.~\ref{fig:medium}). For $U_\Xi=-15$ MeV the threshold structure of Model 1 moves from $2254$--$2263$ MeV to $2239$--$2250$ MeV. If the $\Xi^-p$ threshold is lowered by $S_p=16$ MeV in addition, it falls below the $\Lambda\Lambda$ threshold; the $\Xi^-p$ cusp then disappears from the spectrum, and what remains is the $\Xi^0n$ cusp at $2239$ MeV on top of a broad distribution, which exceeds half of its maximum between $2233$ and $2254$ MeV. Since the reaction takes place mainly at the nuclear surface, where the potentials vary between zero and their central values, the shifts are distributed rather than sharp. A uniform average over shifts between zero and the full values, a crude representation of such a distribution, washes the cusps out into a structureless bump with a maximum near $2250$ MeV and a width of about $30$ MeV. Threshold-related structures are thus expected to be shifted downwards by an amount of the order of $|U_\Xi|$, i.e., by more than half of the distance between the $\Xi N$ and $\Lambda\Lambda$ thresholds, and to be broadened; Fermi motion, absorption, and Pauli blocking, which are not included, will modify the shape further. A narrow state behaves differently. A state of mass $2240$ MeV produced in $K^-(pp)\to K^+H$ at $1.8$ GeV/$c$ with the $K^+$ at forward angles has a momentum of $0.42$ GeV/$c$ ($\beta\gamma=0.19$). For $\Gamma=0.97$ MeV its decay length is $38$ fm ($124$ fm for $0.3$ MeV), and only $6\%$ of the decays occur within $2.5$ fm of the production point. A sufficiently narrow state is therefore expected to decay predominantly outside the nucleus, which may substantially reduce medium-induced modifications of its observed line shape. In-medium mass shifts, collisional broadening, and absorption before escape are not addressed by this estimate. The dependence on the target nucleus may thus provide a further criterion for distinguishing a threshold effect, which is sensitive to the in-medium channel energies, from a narrow state whose decay predominantly occurs outside the nucleus. For a width of $9$ MeV, in contrast, the decay length is $4$ fm, about half of the decays ($45\%$ within $2.5$ fm) would take place inside a light nucleus, and the line shape of such a state would be affected by the medium as well.

\emph{Broad structures.} The hybrid state between the thresholds cannot be broad. If the width is imposed in the LO fit, $\chi^2$ rises from $9.35$ at the minimum to $11.1$ for $\Gamma=2$ MeV, $15.2$ for $3$ MeV, $20.2$ for $4$ MeV, $31.1$ for $6$ MeV, and $48.0$ for $9$ MeV. The reason is that below the $\Xi N$ thresholds the state can decay only into $\Lambda\Lambda$, which carries a weight of $1/8$ in the flavor singlet. A larger width requires a stronger coupling of the bare state to the baryon-baryon channels and, with it, a larger $\Xi N$ component: for $\Gamma=9$ MeV the elementariness has dropped to $\mathrm{Re}\,Z=0.43$, the state is predominantly a $\Xi N$ composite, and, as for the hadronic quasibound state of Sec.~\ref{sec:prox}, $\mathrm{Re}\,a_{\Xi^0n}$ becomes positive ($+0.45$ fm) while $a_{\Lambda\Lambda}=-1.55$ fm; the scattering lengths contribute $42$ of the $48$ units of $\chi^2$. With the lattice effective ranges the limit on the width is lower by another order of magnitude (Sec.~\ref{sec:nlo}). A structure below the $\Xi N$ thresholds with an intrinsic width of several MeV can therefore not be identified with the hybrid state of Model 2. Within the present framework a structure of that width can arise in three ways. (i) As a threshold effect: the cusp structure of Model 1 extends over about $9$ MeV without any pole on the adjacent sheets (Fig.~\ref{fig:medium}), and in a nucleus it is shifted and broadened further, as discussed above. (ii) As a state above the $\Xi N$ thresholds, where the $S$-wave decay into $\Xi N$, which carries half of the singlet, is open. If a width of $9$ MeV is imposed on a pole between the $\Xi^-p$ and $\Sigma^0\Lambda$ thresholds, we find $\chi^2=13.2$ for a pole at $(2261.8-4.5i)$ MeV, directly above the $\Xi^-p$ threshold, and values up to $24$ for poles between $2262$ and $2288$ MeV, compared with $11.35$ for Model 1 and $48.0$ for the same width below the thresholds. A broad state directly above the $\Xi N$ thresholds is thus not favored by the present input, but it is not excluded in the way a broad state between the thresholds is. Its parameters are not determined: without the constraint on the width the fit returns to the decoupled limit, $g^2=0$, for bare masses between $2265$ and $2300$ MeV, and the minima found at still higher masses [item (iii) of the other minima in Sec.~\ref{sec:modelB}, e.g., a pole at $(2329-8i)$ MeV] rest on two or three data points. (iii) As a state that decays inside the nucleus, whose line shape is modified by the medium. A discrimination between these possibilities requires the $\Xi^-p$ spectrum in addition to the $\Lambda\Lambda$ spectrum, the dependence on the target, and a calculation of the reaction beyond the schematic model used here.

\emph{$\Xi^-p$ spectrum.} Above the $\Xi^-p$ threshold the spectra of Models 1 and 2 agree within $5\%$ up to $2300$ MeV [Fig.~\ref{fig:spec}(c)]. The $\Xi^-p$ spectrum is therefore not sensitive to a narrow hybrid state below the thresholds, in line with the insensitivity of the $\Xi^-p\to\Lambda\Lambda$ cross section; the $\Lambda\Lambda$ spectrum between the thresholds is the observable in which such a state appears.

\subsection{Momentum-dependent contact terms and effective ranges}
\label{sec:nlo}
The LO kernels do not reproduce the $\Lambda\Lambda$ effective range, and at LO the six-quark term makes the disagreement larger. To examine whether the conclusions survive when the effective ranges are described, we extended the contact interaction by momentum-dependent terms of the NLO type,
\begin{equation}
\label{eq:nlo}
V^{\rm ct}_{ij}(p',p)=\sum_{R=27,8_s,1}\left[C^{R}+D^{R}\left(p'^2+p^2\right)\right]P^{R}_{ij},
\end{equation}
keeping the Yukawa part with the ESC16 couplings and the sharp cutoff $\Lambda=600$ MeV unchanged. The scattering lengths, the effective ranges of the HAL QCD potential~\cite{Kamiya:2021hdb}, $r_{\Lambda\Lambda}=5.4\pm0.8$ fm, $r_{\Xi^0n}=(1.5\pm0.3)-(0.2\pm0.1)i$ fm, and $r_{\Xi^-p}=(3.7\pm0.3)-(2.7\pm0.3)i$ fm, and the cross sections were fitted simultaneously, i.e., fifteen values with six parameters in Model 1 and eight in Model 2. The LECs were restricted to $|C^{R}|\le300$ GeV$^{-2}$ and $|D^{R}|\le800$ GeV$^{-4}$, and solutions with bound states were discarded as before. This extension serves as a robustness check. It is not a consistent NLO calculation, since the SU(3)-breaking contact terms of the same order are omitted, and the models of reference remain those of LO.

\begin{table*}[t]
\caption{Fits with the momentum-dependent contact terms of Eq.~\eqref{eq:nlo} to fifteen input values (scattering lengths, effective ranges, and cross sections) for $\Lambda=600$ MeV: the three minima A, B, and C found for Model 1. The cross sections are shown in Fig.~\ref{fig:xsec}(c). $C^{R}$ are in GeV$^{-2}$ and $D^{R}$ in GeV$^{-4}$; the other units are those of Table~\ref{tab:fit}. The last two rows give the largest width (in MeV) of a six-quark state between the $\Lambda\Lambda$ and $\Xi^0n$ thresholds that is allowed when the six-quark term is added and all other parameters are refitted, for an increase of $\chi^2$ by $1$ and by $4$ relative to the respective minimum.}
\label{tab:nlo}
\footnotesize
\begin{ruledtabular}
\begin{tabular}{lcccc}
 & A & B & C & Reference\\
\hline
$C^{27}$ & $80$ & $76$ & $300$ & \\
$C^{8_s}$ & $300$ & $210$ & $300$ & \\
$C^{1}$ & $275$ & $38$ & $38$ & \\
$D^{27}$ & $-41$ & $95$ & $531$ & \\
$D^{8_s}$ & $-624$ & $-504$ & $617$ & \\
$D^{1}$ & $800$ & $59$ & $-13$ & \\
\hline
$\chi^2/N_{\rm input}$ & $4.88/15$ & $6.48/15$ & $6.56/15$ & \\
\hline
$a_{\Lambda\Lambda}$ & $-0.33$ & $-0.40$ & $-0.59$ & $-0.78(22)$\\
$a_{\Xi^0n}$ & $-1.97-0.16i$ & $-1.73-0.20i$ & $-1.70-0.10i$ & $-2.07(39)-0.14(8)i$\\
$a_{\Xi^-p}$ & $-1.16-1.59i$ & $-1.12-1.46i$ & $-1.27-1.27i$ & $-1.22(13)-1.57(35)i$\\
$r_{\Lambda\Lambda}$ & $5.47$ & $5.35$ & $4.45$ & $5.4(8)$\\
$r_{\Xi^0n}$ & $1.42-0.26i$ & $1.46-0.20i$ & $1.52-0.30i$ & $1.5(3)-0.2(0)i$\\
$r_{\Xi^-p}$ & $3.59-2.74i$ & $3.52-2.74i$ & $3.41-2.67i$ & $3.7(3)-2.7(2)i$\\
\hline
$\Gamma_{\max}$ ($\Delta\chi^2=1$) & $0.11$ & $0.07$ & $0.05$ & \\
$\Gamma_{\max}$ ($\Delta\chi^2=4$) & $0.22$ & $0.17$ & $0.17$ & \\
\end{tabular}
\end{ruledtabular}
\end{table*}

\emph{Model 1.} With the additional terms the fifteen values are described very well; the cross sections are shown as a band in Fig.~\ref{fig:xsec}(c). We find three minima of comparable quality, $\chi^2=4.9$, $6.5$, and $6.6$ (Table~\ref{tab:nlo}). Their LECs differ widely, and several of them lie at the boundary of the search region; the six LECs are thus not determined individually by the present input. In all three minima the effective ranges are reproduced, with $r_{\Lambda\Lambda}=4.5$--$5.5$ fm, and, among these solutions satisfying the imposed no-bound-state condition, none has a virtual state above the left-hand cut or a pole on the adjacent sheets between the $\Lambda\Lambda$ and the $\Xi^-p$ thresholds. Thus an adjacent-sheet $H$-like resonance is not required when the effective ranges are reproduced with the momentum-dependent interaction considered here. Above the $\Xi N$ thresholds the three minima differ. Minimum C has no pole on any sheet adjacent to the physical region up to $2430$ MeV, like the LO model. Minima A and B have a very narrow pole just below the $\Sigma^0\Lambda$ threshold, at $2307.9$ and $2305.7$ MeV, respectively; in addition, A has a broad pole below the $\Sigma\Sigma$ thresholds, at $(2380-17i)$ MeV, and B a resonance at $(2318.7-5.1i)$ MeV, i.e., between the two highest momenta of the data, which is responsible for the structure of the band in Fig.~\ref{fig:xsec}(c). These poles are artifacts of an underdetermined fit and not predictions. For momenta near the cutoff the terms $D^{R}(p'^2+p^2)$ are as large as the momentum-independent terms or larger ($2|D|_{\max}\Lambda^2=576$ GeV$^{-2}$ compared with $|C|_{\max}=300$ GeV$^{-2}$), several LECs move along flat directions to the boundary of any search region, and above the $\Xi N$ thresholds the interaction is constrained by five cross-section values only. From the extended fits we therefore draw only the two conclusions that are insensitive to these features: the lattice effective ranges can be reproduced without an $H$-like pole between the $\Lambda\Lambda$ and $\Xi N$ thresholds, and the width of a six-quark state in that region is limited to a few tenths of an MeV (see below). They are not used as predictions above the $\Xi N$ thresholds. Minimum C, which is free of them and whose $a_{\Lambda\Lambda}$ lies inside the band of Ref.~\cite{Morita:2014kza}, is the most conservative representative of the extended fits and is used for the illustrations in Figs.~\ref{fig:xsec}, \ref{fig:speed}, and \ref{fig:spec}.

\emph{Model 2.} Starting from each of the three minima we added the six-quark term with $M_0$ between the $\Lambda\Lambda$ and $\Xi^0n$ thresholds and refitted the six LECs and $M_0$ for fixed $g^2$. For the nonzero couplings investigated, the dressed state is found as a pole on the sheet $[-+++++]$, i.e., a hybrid pole remains possible. It is, however, not favored by the fit. When $g^2$ is left free the fits return to $g^2\to0$ for the minima B and C, and for minimum A the six-quark term lowers $\chi^2$ by $0.05$ only. $\chi^2$ increases with the coupling, and relative to the corresponding minimum of Model 1 the width of the state is limited to $0.05$--$0.11$ MeV for $\Delta\chi^2=1$ and to $0.17$--$0.22$ MeV for $\Delta\chi^2=4$, about an order of magnitude below the LO values, with $\mathrm{Re}\,Z\ge0.97$. Within these limits the effective ranges stay close to the lattice values (for A and B, $r_{\Lambda\Lambda}\ge5.0$ fm), and the mass of the state is not constrained. The relation between the coupling and the width depends strongly on the short-range interaction: in minimum A, where the singlet contact interaction is strongly repulsive, a coupling ten times larger than the LO value of Table~\ref{tab:fit} leads to a width of $0.1$ MeV only.

\begin{table}[t]
\caption{Stability of the extended fits and of the limit on the width of the six-quark state: cutoff $\Lambda$ (MeV), bounds imposed on $|C^{R}|$ (GeV$^{-2}$) and $|D^{R}|$ (GeV$^{-4}$), additional constraint, type of the minimum of Model 1 (A, B, or C, according to the minimum of Table~\ref{tab:nlo} that it resembles) with its $\chi^2$ for fifteen input values, and largest width $\Gamma_{\max}$ (MeV) of the six-quark state between the $\Lambda\Lambda$ and $\Xi^0n$ thresholds for an increase of $\chi^2$ by $1$ and by $4$. The first three rows repeat Table~\ref{tab:nlo}.}
\label{tab:stab}
\begin{ruledtabular}
\begin{tabular}{cccccccc}
$\Lambda$ & $|C|_{\max}$ & $|D|_{\max}$ & Constraint & Type & $\chi^2$ & $\Gamma_{\max}^{(1)}$ & $\Gamma_{\max}^{(4)}$\\
\hline
$600$ & $300$ & $800$ & & A & $4.88$ & $0.11$ & $0.22$\\
 & & & & B & $6.48$ & $0.07$ & $0.17$\\
 & & & & C & $6.56$ & $0.05$ & $0.17$\\
$600$ & $600$ & $1600$ &  & A & $3.59$ & $0.09$ & $0.20$\\
 & & &  & C & $5.78$ & $0.05$ & $0.18$\\
$600$ & $1000$ & $3000$ &  & A & $3.57$ & $0.09$ & $0.20$\\
 & & &  & C & $5.46$ & $0.05$ & $0.19$\\
$600$ & $300$ & $800$ & $a_{\Lambda\Lambda}\le-0.56$ fm & C & $6.56$ & $0.04$ & $0.17$\\
 & & &  & B & $9.37$ & $0.05$ & $0.14$\\
$500$ & $300$ & $800$ &  & C & $2.72$ & $0.10$ & $0.28$\\
$500$ & $600$ & $1600$ &  & C & $2.31$ & $0.14$ & $0.34$\\
$800$ & $300$ & $800$ &  & C & $15.06$ & $0.03$ & $0.11$\\
$800$ & $600$ & $1600$ &  & C & $14.20$ & $0.03$ & $0.11$\\
\end{tabular}
\end{ruledtabular}
\end{table}

\emph{Stability.} Since several LECs of Table~\ref{tab:nlo} lie at the boundary of the search region, we examined whether the limit on the width depends on that region, on the cutoff, and on the value of $a_{\Lambda\Lambda}$, which in minima A and B lies outside the band of Ref.~\cite{Morita:2014kza} (Table~\ref{tab:stab}). When the bounds are doubled or more than tripled, the minima of types A and C move to the new boundaries, i.e., along flat directions, and $\chi^2$ decreases to $3.6$ and $5.5$, whereas minimum B is an interior one and does not change. The limits on the width are unaffected: $0.05$--$0.09$ MeV for $\Delta\chi^2=1$ and $0.18$--$0.20$ MeV for $\Delta\chi^2=4$. The same holds when $a_{\Lambda\Lambda}\le-0.56$ fm is enforced, in which case minimum C becomes the lowest one. The dependence on the cutoff is more pronounced. For $\Lambda=500$ MeV the fits are better, $\chi^2=2.3$--$2.7$, and the limit for $\Delta\chi^2=4$ is $0.28$--$0.34$ MeV; for $\Lambda=800$ MeV they are worse, $\chi^2=14$--$15$, and the limit is $0.11$ MeV. In none of these cases does the six-quark term improve the fit, and the minima of type C have no pole on any sheet adjacent to the physical region for the three cutoffs. Over all cases the largest allowed width is $0.03$--$0.14$ MeV for $\Delta\chi^2=1$ and $0.11$--$0.34$ MeV for $\Delta\chi^2=4$. The order of magnitude of the limit is therefore stable, while its precise value depends on the cutoff by about a factor of three.

Within the present extended interaction model and the adopted lattice-QCD effective-range constraints, the allowed hybrid state is thus very narrow, with a conditional upper limit on its width of approximately $0.1$--$0.3$ MeV for $\Delta\chi^2=4$, and the slight preference for a finite coupling found at LO disappears. This bound is conditional on both ingredients: on the form of the momentum-dependent contact interaction, whose LECs are not determined individually, and on the lattice effective ranges and the uncertainties assigned to them. The chosen $\Delta\chi^2$ levels quantify the deterioration of the fit relative to the corresponding hadronic minimum and are not calibrated confidence limits. The LO width of about $1$ MeV is to be regarded as the representative best-fit value when the effective ranges are not imposed. Improved constraints on the effective ranges are the most efficient way to restrict, or to support, a compact component.

\subsection{Comparison with lattice QCD and other interactions}
\label{sec:comp}
\begin{figure*}[t]
\includegraphics[width=0.95\textwidth]{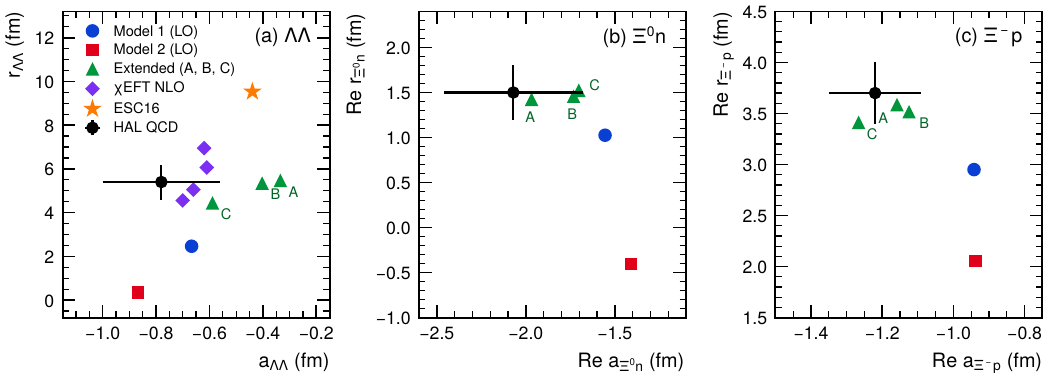}
\caption{Scattering lengths and effective ranges of (a) $\Lambda\Lambda$, (b) $\Xi^0n$, and (c) $\Xi^-p$ in the ${}^1S_0$ partial wave: HAL QCD potential~\cite{Kamiya:2021hdb} (full circles with statistical uncertainties), Model 1 and Model 2 at LO, and the extended fits A, B, and C of Table~\ref{tab:nlo}. For $\Lambda\Lambda$ the results of chiral EFT at NLO for cutoffs of $500$--$650$ MeV~\cite{Haidenbauer:2015zqb} and of the ESC16 potential~\cite{Nagels:2020oqo} are also shown. For the $\Xi N$ channels the real parts are displayed.}
\label{fig:ar}
\end{figure*}

Figure~\ref{fig:ar} compares the low-energy parameters of the present models with those of the HAL QCD potential~\cite{Kamiya:2021hdb} and, for $\Lambda\Lambda$, with chiral EFT at NLO~\cite{Haidenbauer:2015zqb} and with the ESC16 potential~\cite{Nagels:2020oqo}, the approaches with which a quantitative comparison is meaningful at present. All of them agree on a weakly attractive $\Lambda\Lambda$ interaction: $a_{\Lambda\Lambda}=-0.78(22)$ fm (HAL QCD), $-0.61$ to $-0.70$ fm (chiral EFT at NLO), and $-0.44$ fm (ESC16), compared with $-0.67$ fm in Model 1, $-0.87$ fm in Model 2, and $-0.33$ to $-0.59$ fm in the extended fits. The differences appear in the effective range. HAL QCD, chiral EFT at NLO, and ESC16 give $r_{\Lambda\Lambda}=5.4(8)$, $4.6$--$7.0$, and $9.5$ fm, respectively, whereas the LO models yield $2.5$ fm (Model 1) and $0.3$ fm (Model 2). A small effective range is a known property of LO interactions with momentum-independent contact terms, $r_{\Lambda\Lambda}=0.3$--$0.8$ fm in chiral EFT at LO~\cite{Haidenbauer:2015zqb}; the Yukawa part of the meson exchange improves on this in Model 1 but does not remove the deficiency. The extended fits, for which the HAL QCD effective ranges are input, give $4.5$--$5.5$ fm. For the $\Xi N$ channels only the HAL QCD potential provides values in the particle basis with the physical thresholds. Model 1 reproduces the real parts of the scattering lengths within one to two standard deviations and those of the effective ranges within $1.6$ ($\Xi^0n$) and $2.5$ ($\Xi^-p$) standard deviations, without having been fitted to the latter; in Model 2 the effective ranges deviate, as discussed in Sec.~\ref{sec:modelB}. In the $I=1$ sector, $a_{\Xi^0p}=0.16$ fm is of the same sign and order of magnitude as $0.31$--$0.39$ fm in chiral EFT at NLO~\cite{Haidenbauer:2015zqb} and $0.56$ fm in ESC16~\cite{Nagels:2020oqo}.

The pole content of Model 1 is that of these interactions: the HAL QCD potential has neither a bound nor a quasibound state~\cite{Sasaki:2019qnh,Kamiya:2021hdb}, and ESC16 has no bound state in the $S=-2$ sector~\cite{Nagels:2020oqo}. The element that goes beyond them is the hybrid state of Model 2, which leaves the scattering lengths within the range spanned by these approaches and changes the amplitude only in a narrow energy interval between the thresholds, and, at LO, the effective ranges.

\subsection{Further effects}
\label{sec:further}
Several modifications of the two models were examined, partly with other coupling constants. We summarize them here without presenting them in detail.

\begin{table}[t]
\caption{Cutoff dependence: $\chi^2$ of Models 1 and 2 for ten input values, and bare mass $M_0$ (MeV), coupling $g^2$ (GeV$^{-1}$), mass $M_p=\mathrm{Re}\sqrt{s_p}$ and width $\Gamma$ of the pole (MeV), and elementariness $Z$ of the hybrid state of Model 2. The cutoff $\Lambda$ is in MeV; the parameters are refitted for each $\Lambda$.}
\label{tab:cut}
\begin{ruledtabular}
\begin{tabular}{cccccccc}
$\Lambda$ & $\chi^2_{1}$ & $\chi^2_{2}$ & $M_0$ & $g^2$ & $M_p$ & $\Gamma$ & $Z$\\
\hline
$500$ & $10.43$ & $9.13$ & $2245.1$ & $0.033$ & $2243.5$ & $0.78$ & $0.96-0.02i$\\
$600$ & $11.35$ & $9.35$ & $2242.8$ & $0.041$ & $2240.2$ & $0.97$ & $0.95-0.03i$\\
$800$ & $13.99$ & $10.46$ & $2240.2$ & $0.046$ & $2235.8$ & $0.86$ & $0.93-0.04i$\\
\end{tabular}
\end{ruledtabular}
\end{table}

\begin{figure*}[t]
\includegraphics[width=0.80\textwidth]{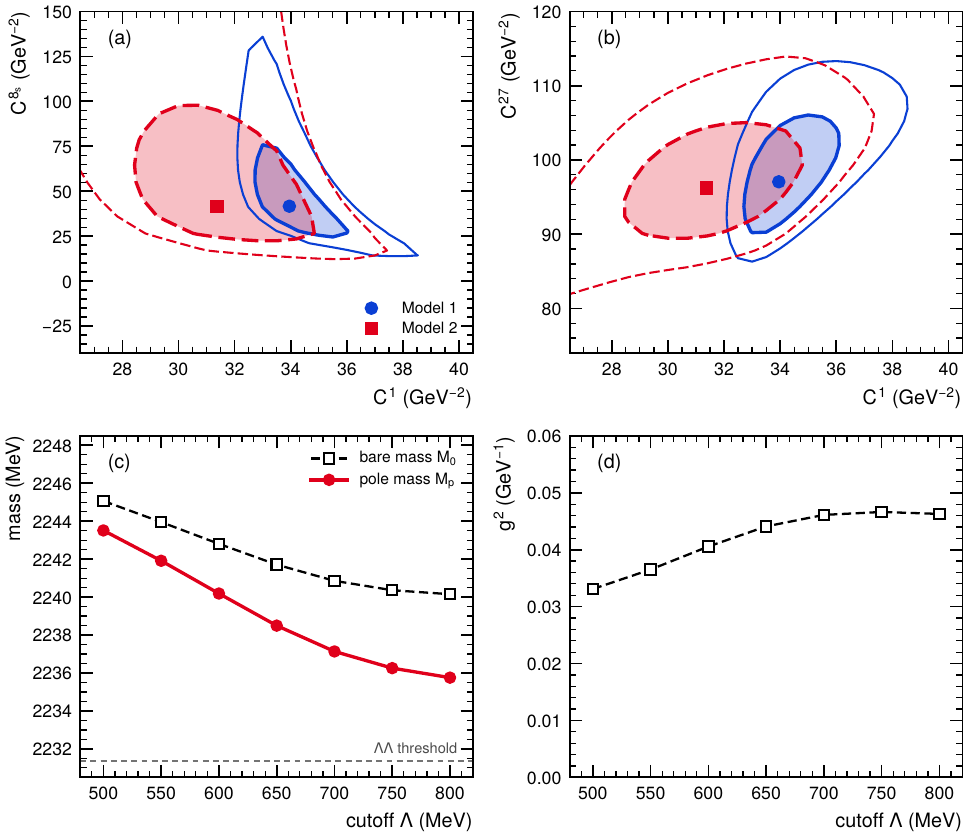}
\caption{(a), (b) Regions of the LECs allowed by the ten input values for $\Lambda=600$ MeV: contours of $\Delta\chi^2=2.30$ (thick lines, shaded) and $6.18$ (thin lines) relative to the respective minimum, corresponding to $68\%$ and $95\%$ for two parameters, for Model 1 (solid) and Model 2 (dashed). The remaining parameters are refitted at each point; in Model 2 the bare mass is kept between the $\Lambda\Lambda$ and $\Xi^0n$ thresholds. The symbols mark the minima; the outer contour of Model 2 is not closed within the range shown. (c), (d) Cutoff dependence of the bare mass $M_0$, the pole mass $M_p$, and the coupling $g^2$ of the hybrid state of Model 2.}
\label{fig:par}
\end{figure*}

\emph{Parameter regions.} The regions of the LECs that are allowed by the input are shown in Figs.~\ref{fig:par}(a) and \ref{fig:par}(b). The singlet LEC is the best determined one, $C^{1}\simeq33$--$36$ GeV$^{-2}$ within the $68\%$ contour of Model 1, with a steep rise of $\chi^2$ towards smaller values, i.e., stronger singlet attraction, and $C^{27}$ is confined to $90$--$105$ GeV$^{-2}$, whereas $C^{8_s}$ may vary between $28$ and $75$ GeV$^{-2}$. In Model 2 the regions are displaced towards smaller $C^{1}$, because part of the singlet interaction is carried by the pole term, and they are wider, $C^{1}=29$--$34$ GeV$^{-2}$; the regions of the two models overlap. All three LECs are repulsive throughout the allowed regions.

\emph{Cutoff.} The quality of the fits varies moderately with the cutoff, the change of $\Lambda$ being compensated by the LECs (Table~\ref{tab:cut}). The minimum of Model 2 with a hybrid state exists for the three cutoffs: the pole moves from $2243.5$ to $2235.8$ MeV as $\Lambda$ increases from $500$ to $800$ MeV, the width stays between $0.8$ and $1.0$ MeV, and $\mathrm{Re}\,Z=0.93$--$0.96$. The composition changes little (Table~\ref{tab:comp}); the baryon-baryon components, and with them the imaginary parts, grow with the cutoff. The pole content of Model 1 does not change. The bare parameters $M_0$ and $g^2$ depend on the cutoff, as expected for scheme-dependent quantities [Figs.~\ref{fig:par}(c) and \ref{fig:par}(d)]: $M_0$ decreases from $2245.1$ to $2240.2$ MeV, and $g^2$ increases from $0.033$ GeV$^{-1}$ to about $0.047$ GeV$^{-1}$, where it levels off for $\Lambda\gtrsim700$ MeV. The pole mass follows the bare mass at a distance of $1.6$--$4.4$ MeV. The cutoff itself cannot be determined from the input.

\emph{Coupling constants.} The pseudoscalar couplings of ESC16 are the only meson-exchange input of the present models. As a check of the sensitivity to this input we repeated the LO analysis with the couplings of the older Nijmegen soft-core potential NSC97f~\cite{Rijken:1998yy,Stoks:1999bz}, which are not SU(3) symmetric. We do not regard that potential as a reference for the $S=-2$ sector and quote only the qualitative outcome. The amplitude without the six-quark term again has neither a bound state nor an adjacent-sheet pole, and a six-quark state between the thresholds is allowed if it is narrow, but it is not preferred. The compatibility of a narrow hybrid state with the input is thus not specific to the ESC16 couplings, whereas the slight preference for a finite coupling is.

\emph{Zero-range part of the meson exchange.} For the SU(3)-symmetric ESC16 couplings the constant term of Eq.~\eqref{eq:OME} is absorbed by the contact terms exactly, up to $0.6\%$ caused by $\Lambda$-$\Sigma^0$ mixing, so that dropping it is not an approximation.

\emph{Form factors and further exchanges.} From ESC16 we take only the pseudoscalar coupling constants; the Yukawa part of the exchange is evaluated in the static approximation and without vertex form factors. The complete ESC16 potential contains in addition vector, scalar, and axial-vector mesons, two-meson and meson-pair exchanges, diffractive contributions, and Gaussian form factors~\cite{Nagels:2014qqa,Nagels:2015lfa,Nagels:2020oqo}. In the present approach all short-range dynamics is represented by the contact terms and the cutoff. Replacing the sharp cutoff by a smooth exponential regulator, which we tested with the NSC97f couplings, leads to a fit of similar quality and to the same pole content. We also note that meson exchange alone cannot replace the contact terms: with Nijmegen couplings for pseudoscalar, scalar, and vector mesons and without contact terms all channels are strongly overbound in our framework.

\emph{SU(3)-breaking contact terms.} The contact terms retain the SU(3)-symmetric operator structure with LECs adjusted in the $S=-2$ sector, and the six-quark state couples to the pure flavor singlet. Exploratory fits with one of the SU(3)-breaking contact operators that contribute at $S=-2$ reproduce the scattering lengths more accurately; apart from solutions with a deeply bound state, their pole content is that of the model without breaking terms. SU(3) breaking in the vertex of the six-quark state would change its partial widths but was not studied. A consistent NLO calculation with these terms and with the momentum-dependent terms of Sec.~\ref{sec:nlo} remains to be done.

\emph{Lattice input.} The uncertainties assigned to the lattice scattering lengths (Table~\ref{tab:input}) combine the statistical and systematic uncertainties of Ref.~\cite{Kamiya:2021hdb}. With the statistical uncertainties alone, Models 1 and 2 give $\chi^2=13.1$ and $11.6$, and the hybrid pole is found at $(2240.7-0.4i)$ MeV; with all lattice uncertainties doubled, $\chi^2=5.1$ and $4.0$, and the pole is at $(2236.1-0.5i)$ MeV. In both cases Model 1 has no bound state and no adjacent-sheet pole, and the minimum of Model 2 with a hybrid state persists, with $\mathrm{Re}\,Z=0.94$--$0.96$ and an improvement of $\chi^2$ by $1.1$--$1.6$ only. The conclusions are thus not sensitive to the weights given to the lattice input, as long as the signs of the real parts of the $\Xi N$ scattering lengths are retained.

\emph{Higher partial waves and treatment of the data.} The measured cross sections contain all partial waves, whereas we calculate the ${}^1S_0$ contribution, and the preference of Model 2 for a finite coupling stems from the cross sections. To test its robustness we subtracted a momentum-independent background from the data before fitting. For a background of $0.3$ mb Models 1 and 2 give practically the same $\chi^2$ ($3.7$), with $g^2=0.007$ GeV$^{-1}$, and for $0.6$ mb the fit of Model 2 returns $g^2=0$ ($\chi^2=2.2$ for both models). A hybrid state then remains allowed, with a width below about $0.8$ and $0.3$ MeV, respectively, for $\Delta\chi^2=1$, but it is no longer preferred. A reliable separation of the partial waves, which requires $P$-wave contact terms on the theoretical side, is therefore needed before the cross sections can be used as evidence for or against the state.

\emph{Definition of the uncertainties.} The values of $\chi^2$ and the boundaries in $\Delta\chi^2$ quoted in this work depend on the uncertainties assigned to the input, which involve choices: the arithmetic mean of the asymmetric uncertainties of the cross sections, and lattice values that are treated as uncorrelated, with combined statistical and systematic uncertainties. In addition to the variations of the lattice weights described above, we repeated the LO fits with the larger of the two uncertainties of each cross section, which gives $\chi^2=6.9$ for Model 1 and $6.2$ for Model 2 with the hybrid pole at $(2242.3-0.3i)$ MeV, and with the smaller one (but not below $0.1$ mb), which gives $19.1$ and $16.0$ with the pole at $(2234.7-0.3i)$ MeV. In all these variants Model 1 has neither a bound state nor an adjacent-sheet pole, the minimum of Model 2 with a hybrid state exists, with a pole between $2235$ and $2242$ MeV, a width of $0.6$--$1.0$ MeV, and $\mathrm{Re}\,Z=0.94$--$0.97$, and the improvement over Model 1, $\Delta\chi^2=-0.7$ to $-3.1$, remains insignificant. The numerical values of $\chi^2$ are thus sensitive to the definition of the uncertainties, whereas the conclusions are not.

\emph{On-shell factorization.} One may be tempted to retain the algebraic form of Eq.~\eqref{eq:onshell} also for the meson-exchange kernel by evaluating it at the on-shell momenta. This is not viable here. Between the $\Lambda\Lambda$ and $\Xi N$ thresholds the closed channels have imaginary on-shell momenta $k=i\kappa$ with $\kappa\simeq160$--$420$ MeV, far beyond the branch points of the pion-exchange potential at $\kappa=m_\pi/2$ and $\kappa=m_\pi$; the on-shell potential becomes complex and multivalued, and the resulting $\Lambda\Lambda$ amplitude violates unitarity. The consequences of the one-pion-exchange left-hand cut close to a threshold were analyzed for another system in Ref.~\cite{Du:2023hlu}.

\subsection{Scope and limitations}
The conclusions drawn above are conditional on the form of the interaction and on the input. (i) The models of reference are of LO and do not describe the $\Lambda\Lambda$ effective range; the extension by momentum-dependent contact terms in Sec.~\ref{sec:nlo} is a robustness check in which the LECs are not determined individually, and not a consistent NLO calculation. (ii) The $\Xi N$ input is taken from lattice QCD without Coulomb interaction, with uncertainties that are treated as uncorrelated because the correlations are not available, and the conclusions on a dynamically generated quasibound state rest on the sign of the real parts of the lattice $\Xi N$ scattering lengths and on the class of kernels considered. (iii) The cross sections were not measured on free protons but deduced from the ${}^{12}\mathrm{C}(K^-,K^+\Lambda\Lambda)$ yield within an eikonal model~\cite{Jung:2025hrx}; they contain all partial waves, and the arithmetic mean of their upper and lower uncertainties was used. (iv) The six-quark state is introduced in the simplest possible way, with an energy-independent SU(3)-symmetric vertex and without a form factor of its own; its bare mass and coupling are scheme-dependent parameters that are not related to a quark model, the separation of the short-range interaction into the contact and the pole term is not unique, and $Z$ and $X_i$ are model-dependent, complex quantities. (v) The improvement of the fit by the six-quark term is not statistically significant, the information criteria do not favor Model 2, and the improvement disappears when a moderate higher-partial-wave background is allowed for or when the effective ranges are fitted. (vi) With the meson exchange the unphysical sheets can be explored only inside the domain bounded by the left-hand cuts. (vii) The mass of the hybrid state is only loosely determined, and above the $\Xi N$ thresholds, including the region of the $\Sigma\Lambda$ and $\Sigma\Sigma$ thresholds, the amplitude is constrained by five cross-section values only. (viii) The line shapes are schematic, and the nuclear medium enters only through constant shifts of the $\Xi N$ thresholds. For these reasons the results should be read as statements about the consistency of specific scenarios with the present input, i.e., as constraints on the possibility of an $H$-like state and not as a demonstration of its existence.
\section{Summary and future perspectives}
\label{sec:sum}
We have investigated the pole structure of the $S=-2$, ${}^1S_0$ baryon-baryon amplitude in a six-channel approach in the particle basis and examined in which form an $H$-like state can coexist with the $\Lambda\Lambda$ scattering length, the lattice QCD results for the $\Xi N$ scattering lengths, and the $\Xi^-p\to\Lambda\Lambda$ cross sections deduced by the J-PARC E42 Collaboration. Two models were compared: Model 1, which consists of the finite-range part of the pseudoscalar-meson exchange with the pseudoscalar coupling constants of the ESC16 model and three SU(3)-symmetric contact terms, and Model 2, in which a bare flavor-singlet six-quark state is coupled to the baryon-baryon channels in addition and all parameters are fitted simultaneously.

\emph{Hadronic scenario (Model 1).} The ten input values are described with $\chi^2=11.4$. The amplitude has neither a bound state nor a resonance on the sheets adjacent to the physical region. A $\Xi N$ quasibound state generated by the baryon-baryon interaction cannot be accommodated ($\chi^2\simeq250$): in all kernels of this type that we examined such a pole is accompanied by positive real parts of the $\Xi N$ scattering lengths, opposite to the lattice results, whereas the cross sections and $a_{\Lambda\Lambda}$ are not decisive, since without the lattice $\Xi N$ input they are described equally well with a quasibound state. With momentum-dependent contact terms the lattice effective ranges are reproduced as well ($\chi^2=4.9$--$6.6$ for fifteen values), without an adjacent-sheet pole between the $\Lambda\Lambda$ and $\Xi N$ thresholds in the accepted solutions satisfying the no-bound-state condition. A purely hadronic $H$-like state close to the thresholds is thus strongly constrained, within the lattice scattering lengths and the class of ESC16-based hadronic interactions considered here.

\emph{Hybrid scenario (Model 2).} With the six-quark state the LO fit has a minimum, $\chi^2=9.4$, at which the amplitude possesses a pole at $(2240.2-0.49i)$ MeV on the sheet adjacent to the physical region between the $\Lambda\Lambda$ and $\Xi^0n$ thresholds, i.e., a $\Xi N$ quasibound state that appears as a $\Lambda\Lambda$ resonance with a width of $1$ MeV, while $a_{\Lambda\Lambda}$ and the real parts of the $\Xi N$ scattering lengths remain negative. The pole evolves continuously from the bare state when the coupling is switched on. Its elementariness, $Z=0.95-0.03i$, and its channel compositeness, a few percent mainly in the $\Xi N$ channels, characterize it, within the present model, as a hybrid that is dominated by the bare-state component and owes its width and its visibility in $\Lambda\Lambda$ scattering to a small baryon-baryon admixture; in the $\Lambda\Lambda$ elastic cross section it appears as a narrow maximum followed by a zero, and in the $\Lambda\Lambda$ invariant-mass spectrum generated by a $\Xi^-p$ source as a narrow peak followed by a depletion, whereas the $\Xi^-p$ spectrum is not affected. The minimum exists for cutoffs between $500$ and $800$ MeV. The mass is only loosely determined: within $\Delta\chi^2=1$ it lies between $2233$ and $2250$ MeV, with a width between $0.2$ and $1.7$ MeV, and at the level $\Delta\chi^2=4$ it is not constrained between the thresholds, whereas the width remains below $2.6$ MeV. Model 2 is not statistically superior to Model 1: the improvement is $\Delta\chi^2=-2.0$ for two additional parameters, and $\chi^2$ per degree of freedom and the information criteria are slightly better for Model 1. When the lattice effective ranges are fitted with momentum-dependent contact terms, a hybrid pole remains possible but is not favored; within that extended model and the adopted effective-range constraints the conditional upper limit on its width is approximately $0.1$--$0.3$ MeV for $\Delta\chi^2=4$, a limit whose order of magnitude is stable against the range allowed for the LECs, the cutoff, and a constraint on $a_{\Lambda\Lambda}$. Solutions in which the six-quark state is bound below the $\Lambda\Lambda$ threshold are either excluded by the Nagara event or predict a large negative $\Lambda\Lambda$ effective range.

\emph{Conclusion.} The essential result is not a proof that a hybrid state exists but a constraint on the form in which an $H$-like state can exist. (i) Within the lattice scattering lengths and the hadronic interactions considered here, the purely hadronic scenario is strongly constrained: the acceptable LO fits have no bound $H$ dibaryon, and no molecular $\Xi N$ quasibound state is found to be compatible with the input in the parameter regions investigated. (ii) The hybrid scenario allows a narrow $H$-like resonance below the $\Xi N$ thresholds to coexist with negative real parts of the $\Xi N$ scattering lengths, with $a_{\Lambda\Lambda}$, and with the measured cross sections, provided that the state is dominantly compact and narrow, $\Gamma\lesssim2$--$3$ MeV at LO and, within the extended model with momentum-dependent contact terms and the adopted lattice effective-range constraints, $\Gamma\lesssim0.1$--$0.3$ MeV for $\Delta\chi^2=4$. These are conditional fit-based limits, not calibrated confidence bounds. (iii) The absence of a molecular state therefore does not exclude a compact $H$. Here \textit{compact} refers to the bare state of the model. The value of $Z$ shows that this component dominates, but $Z$ is an indicator defined within the model: it depends on the definition of the bare state, on the cutoff, and on the way in which the short-range interaction is divided between the contact term and the pole term. It is not a model-independent probability of a six-quark configuration and should not be identified with a quantity of a microscopic quark model; the scattering input does not determine the microscopic nature of the compact component. Likewise, the term $\Xi N$ quasibound state characterizes the position of the pole and not a molecular composition. The preference for a finite coupling found at LO with the ESC16 couplings is weak, and it disappears when a higher-partial-wave background in the cross sections is allowed for, when other meson-exchange couplings are used, or when the effective ranges are fitted; in all these cases, however, the state remains allowed as long as it is narrow. Conversely, within the class of interactions studied here, the observation of a narrow $\Lambda\Lambda$ resonance between the thresholds together with negative real parts of the $\Xi N$ scattering lengths would point to a dominantly compact state, since we did not find this combination for the baryon-baryon interaction alone. A structure with an intrinsic width of several MeV, on the other hand, is strongly disfavored as a hybrid state between the thresholds within the present model ($\chi^2=48$ for $\Gamma=9$ MeV). In the present framework such a width is characteristic of the cusp structure at the $\Xi N$ thresholds, which for a $\Xi^-p$ source extends over about $9$ MeV without any pole on the adjacent sheets and which is shifted to lower masses and broadened in a nucleus, or of a state above the $\Xi N$ thresholds; a sufficiently narrow state, in contrast, is expected to decay predominantly outside the nucleus and may exhibit smaller medium-induced modifications of its observed line shape.

The most discriminating observables are the effective ranges, which constrain the coupling of a compact state to the baryon-baryon continuum and thereby its width, and the $\Lambda\Lambda$ elastic scattering amplitude between the thresholds. Natural extensions of the present work include a consistent next-to-leading-order treatment of the contact interaction, incorporating momentum-dependent and SU(3)-breaking terms, along with the inclusion of the ${}^3P_J$ and ${}^3S_1$ partial waves, as well as the additional meson exchanges and form factors of the ESC16 model. Further theoretical developments could involve a microscopic estimate of the mass and coupling of the six-quark state, alongside direct calculations of the $\Lambda\Lambda$ and $\Xi^-p$ invariant-mass spectra from the $(K^-,K^+)$ reaction~\cite{Ahn:2018qak}, beyond the schematic line shapes shown here, and of the $\Lambda\Lambda$ and $\Xi^-p$ correlation functions~\cite{ALICE:2019eol,ALICE:2019hdt}. On the experimental side, our conclusions would be considerably sharpened by a high-resolution search for a narrow structure in the $\Lambda\Lambda$ invariant mass between $2231$ and $2254$ MeV, measurements of the $\Xi^-p\to\Lambda\Lambda$ cross section above $0.65$ GeV/$c$, and a direct determination of the sign of the $\Xi N$ scattering lengths and of the $\Lambda\Lambda$ effective range.
\section*{Acknowledgment}
The authors are grateful for valuable discussions with Atsushi Hosaka (RCNP/The University of Osaka) for the redefinition of the OME potential in terms of the Yukawa and contact interactions. This work was supported by grants from the National Research Foundation of Korea (NRF), funded by the Korean government (MSIT) (RS-2025-16065906, RS-2026-25616630, RS-2026-25611774, and RS-2024-00436392).
\section*{AI Use Disclosure}
Claude (Anthropic; model Claude Fable 5.2) was used to assist in the development and debugging of numerical codes, numerical calculations, visualization of calculated results, preparation of parts of the manuscript, and bibliographic checks. GPT-6.2 (OpenAI) was used for critical assessment of manuscript drafts and suggestions for revisions. The physical framework, research objectives, and scientific interpretation were determined by the authors. All AI-assisted outputs were reviewed and verified by the authors, including numerical results, figures, and references. The authors take full responsibility for the accuracy, originality, and scientific conclusions of this work.
\appendix
\section{SU(3) content of the contact potentials}
\label{app:su3}
In the isospin basis the contact potential of Eq.~\eqref{eq:contact} for the ${}^1S_0$ partial wave reads, for $I=0$ with the channels $\Lambda\Lambda$, $\Xi N$, and $\Sigma\Sigma$,
\begin{align}
V_{\Lambda\Lambda,\Lambda\Lambda}&=\frac{1}{40}\left(27C^{27}+8C^{8_s}+5C^{1}\right), &
V_{\Lambda\Lambda,\Xi N}&=\frac{1}{40}\left(-18C^{27}+8C^{8_s}+10C^{1}\right),\nonumber\\
V_{\Lambda\Lambda,\Sigma\Sigma}&=\frac{\sqrt{3}}{40}\left(3C^{27}-8C^{8_s}+5C^{1}\right), &
V_{\Xi N,\Xi N}&=\frac{1}{40}\left(12C^{27}+8C^{8_s}+20C^{1}\right),\nonumber\\
V_{\Xi N,\Sigma\Sigma}&=\frac{\sqrt{3}}{40}\left(-2C^{27}-8C^{8_s}+10C^{1}\right), &
V_{\Sigma\Sigma,\Sigma\Sigma}&=\frac{1}{40}\left(C^{27}+24C^{8_s}+15C^{1}\right),
\end{align}
for $I=1$ with the channels $\Xi N$ and $\Sigma\Lambda$,
\begin{equation}
V_{\Xi N,\Xi N}=\frac{1}{5}\left(2C^{27}+3C^{8_s}\right),\qquad
V_{\Xi N,\Sigma\Lambda}=\frac{\sqrt{6}}{5}\left(C^{27}-C^{8_s}\right),\qquad
V_{\Sigma\Lambda,\Sigma\Lambda}=\frac{1}{5}\left(3C^{27}+2C^{8_s}\right),
\end{equation}
and $V_{\Sigma\Sigma,\Sigma\Sigma}=C^{27}$ for $I=2$. The signs of the off-diagonal elements depend on the phase convention for the isospin states; the expressions above agree with those of Ref.~\cite{Polinder:2007mp} up to such phases. The particle-basis matrices used in the calculation follow from these expressions by the appropriate isospin rotation and were generated numerically as described in Sec.~\ref{sec:form}.
\section{Cross-section convention and detailed balance}
\label{app:xsec}
The channel states are unit-normalized flavor-symmetric states, so that the partial-wave equations and the unitarity relation $S^\dagger S=1$ have the same form for channels with identical and with distinguishable baryons. An unpolarized initial state of two distinguishable spin-$\tfrac12$ baryons has the weight $1/4$ in the spin-singlet state, which gives the factor $\pi/(4k_i^2)$ in Eq.~\eqref{eq:xsec}. For two identical baryons the properly antisymmetrized plane wave has twice the overlap probability with the ${}^1S_0$ partial wave, which is the origin of the factor $(1+\delta_{B_1B_2})$ for the initial state; no additional factor arises for identical particles in the final state, since the unit-normalized state is counted once. For elastic scattering of identical baryons this yields the familiar low-energy limit $\sigma\to2\pi a^2$, compared with $\pi a^2$ for the singlet contribution of distinguishable baryons. Because the $S$ matrix is symmetric, Eq.~\eqref{eq:xsec} implies the detailed-balance relation
\begin{equation}
\frac{k_i^2\,\sigma_{i\to f}}{1+\delta_i}=\frac{k_f^2\,\sigma_{f\to i}}{1+\delta_f},
\qquad\text{e.g.,}\qquad
\sigma(\Lambda\Lambda\to\Xi^-p)=2\,\frac{k_{\Xi^-p}^2}{k_{\Lambda\Lambda}^2}\,\sigma(\Xi^-p\to\Lambda\Lambda),
\end{equation}
which is the standard relation for reactions with two identical particles on one side. Numerically it is satisfied to $13$ digits, the $S$ matrix being symmetric to $10^{-14}$ and unitary to $10^{-10}$. As a further check, the ${}^1S_0$ reaction cross section of the $\Xi^-p$ channel never exceeds the unitarity limit $\pi/(4k^2)$; at $\sqrt{s}=2290$ MeV it amounts to $76\%$ of this limit in Model 1.


\begin{thebibliography}{99}
\bibitem{Jaffe:1976yi} R.~L.~Jaffe, Phys. Rev. Lett. \textbf{38}, 195 (1977); \textbf{38}, 617(E) (1977).
\bibitem{Oka:1988yq} M.~Oka, Phys. Rev. D \textbf{38}, 298 (1988).
\bibitem{Takahashi:2001nm} H.~Takahashi \textit{et al.}, Phys. Rev. Lett. \textbf{87}, 212502 (2001).
\bibitem{Nakazawa:2015joa} K.~Nakazawa \textit{et al.}, Prog. Theor. Exp. Phys. \textbf{2015}, 033D02 (2015).
\bibitem{Hayakawa:2020oam} S.~H.~Hayakawa \textit{et al.} (J-PARC E07 Collaboration), Phys. Rev. Lett. \textbf{126}, 062501 (2021).
\bibitem{Ahn:1998fj} J.~K.~Ahn \textit{et al.} (KEK-PS E224 Collaboration), Phys. Lett. B \textbf{444}, 267 (1998).
\bibitem{Yoon:2007aq} C.~J.~Yoon \textit{et al.}, Phys. Rev. C \textbf{75}, 022201(R) (2007).
\bibitem{Kim:2013vym} B.~H.~Kim \textit{et al.} (Belle Collaboration), Phys. Rev. Lett. \textbf{110}, 222002 (2013).
\bibitem{ALICE:2015udw} ALICE Collaboration, Phys. Lett. B \textbf{752}, 267 (2016) [arXiv:1506.07499].
\bibitem{Ahn:2018qak} J.~K.~Ahn (J-PARC E42 Collaboration), Proc. Sci. \textbf{Hadron2017}, 124 (2018).
\bibitem{STAR:2014dcy} L.~Adamczyk \textit{et al.} (STAR Collaboration), Phys. Rev. Lett. \textbf{114}, 022301 (2015).
\bibitem{ALICE:2018ysd} S.~Acharya \textit{et al.} (ALICE Collaboration), Phys. Rev. C \textbf{99}, 024001 (2019).
\bibitem{ALICE:2019eol} S.~Acharya \textit{et al.} (ALICE Collaboration), Phys. Lett. B \textbf{797}, 134822 (2019).
\bibitem{Morita:2014kza} K.~Morita, T.~Furumoto, and A.~Ohnishi, Phys. Rev. C \textbf{91}, 024916 (2015).
\bibitem{ALICE:2019hdt} S.~Acharya \textit{et al.} (ALICE Collaboration), Phys. Rev. Lett. \textbf{123}, 112002 (2019).
\bibitem{ALICE:2020mfd} S.~Acharya \textit{et al.} (ALICE Collaboration), Nature (London) \textbf{588}, 232 (2020); \textbf{590}, E13(E) (2021).
\bibitem{Ahn:2005jz} J.~K.~Ahn \textit{et al.}, Phys. Lett. B \textbf{633}, 214 (2006).
\bibitem{Jung:2025hrx} W.~S.~Jung \textit{et al.} (J-PARC E42 Collaboration), Prog. Theor. Exp. Phys. \textbf{2025}, 091D01 (2025).
\bibitem{Beane:2010hg} S.~R.~Beane \textit{et al.} (NPLQCD Collaboration), Phys. Rev. Lett. \textbf{106}, 162001 (2011).
\bibitem{Inoue:2010es} T.~Inoue \textit{et al.} (HAL QCD Collaboration), Phys. Rev. Lett. \textbf{106}, 162002 (2011).
\bibitem{Inoue:2011ai} T.~Inoue \textit{et al.} (HAL QCD Collaboration), Nucl. Phys. A \textbf{881}, 28 (2012).
\bibitem{Green:2021qol} J.~R.~Green, A.~D.~Hanlon, P.~M.~Junnarkar, and H.~Wittig, Phys. Rev. Lett. \textbf{127}, 242003 (2021).
\bibitem{Haidenbauer:2011ah} J.~Haidenbauer and U.-G.~Mei{\ss}ner, Phys. Lett. B \textbf{706}, 100 (2011).
\bibitem{Haidenbauer:2011za} J.~Haidenbauer and U.-G.~Mei{\ss}ner, Nucl. Phys. A \textbf{881}, 44 (2012).
\bibitem{Sasaki:2019qnh} K.~Sasaki \textit{et al.} (HAL QCD Collaboration), Nucl. Phys. A \textbf{998}, 121737 (2020).
\bibitem{Kamiya:2021hdb} Y.~Kamiya  \textit{et al.}, 
Phys. Rev. C \textbf{105}, 014915 (2022).
\bibitem{Rijken:1998yy} Th.~A.~Rijken, V.~G.~J.~Stoks, and Y.~Yamamoto, Phys. Rev. C \textbf{59}, 21 (1999).
\bibitem{Stoks:1999bz} V.~G.~J.~Stoks and Th.~A.~Rijken, Phys. Rev. C \textbf{59}, 3009 (1999).
\bibitem{Rijken:2006kg} Th.~A.~Rijken and Y.~Yamamoto, arXiv:nucl-th/0608074.
\bibitem{Nagels:2014qqa} M.~M.~Nagels, Th.~A.~Rijken, and Y.~Yamamoto, Phys. Rev. C \textbf{99}, 044002 (2019).
\bibitem{Nagels:2015lfa} M.~M.~Nagels, Th.~A.~Rijken, and Y.~Yamamoto, Phys. Rev. C \textbf{99}, 044003 (2019).
\bibitem{Nagels:2020oqo} M.~M.~Nagels, Th.~A.~Rijken, and Y.~Yamamoto, Phys. Rev. C \textbf{102}, 054003 (2020).
\bibitem{Fujiwara:2006yh} Y.~Fujiwara, Y.~Suzuki, and C.~Nakamoto, Prog. Part. Nucl. Phys. \textbf{58}, 439 (2007).
\bibitem{Polinder:2007mp} H.~Polinder, J.~Haidenbauer, and U.-G.~Mei{\ss}ner, Phys. Lett. B \textbf{653}, 29 (2007).
\bibitem{Haidenbauer:2015zqb} J.~Haidenbauer, U.-G.~Mei{\ss}ner, and S.~Petschauer, Nucl. Phys. A \textbf{954}, 273 (2016).
\bibitem{Polinder:2006zh} H.~Polinder, J.~Haidenbauer, and U.-G.~Mei{\ss}ner, Nucl. Phys. A \textbf{779}, 244 (2006).
\bibitem{Haidenbauer:2013oca} J.~Haidenbauer, S.~Petschauer, N.~Kaiser, U.-G.~Mei{\ss}ner, A.~Nogga, and W.~Weise, Nucl. Phys. A \textbf{915}, 24 (2013).
\bibitem{Haidenbauer:2019boi} J.~Haidenbauer, U.-G.~Mei{\ss}ner, and A.~Nogga, Eur. Phys. J. A \textbf{56}, 91 (2020).
\bibitem{Li:2018tbt} K.-W.~Li, T.~Hyodo, and L.-S.~Geng, Phys. Rev. C \textbf{98}, 065203 (2018).
\bibitem{J-PARCE40:2021qxa} K.~Miwa \textit{et al.} (J-PARC E40 Collaboration), Phys. Rev. C \textbf{104}, 045204 (2021).
\bibitem{J-PARCE40:2021bgw} K.~Miwa \textit{et al.} (J-PARC E40 Collaboration), Phys. Rev. Lett. \textbf{128}, 072501 (2022).
\bibitem{J-PARCE40:2022nvq} T.~Nanamura \textit{et al.} (J-PARC E40 Collaboration), Prog. Theor. Exp. Phys. \textbf{2022}, 093D01 (2022).
\bibitem{Mihaylov:2023ahn} D.~L.~Mihaylov, J.~Haidenbauer, and V.~Mantovani Sarti, Phys. Lett. B \textbf{850}, 138550 (2024).
\bibitem{Filikhin:2002wm} I.~N.~Filikhin and A.~Gal, Nucl. Phys. A \textbf{707}, 491 (2002).
\bibitem{Hiyama:2010zz} E.~Hiyama, M.~Kamimura, Y.~Yamamoto, T.~Motoba, and Th.~A.~Rijken, Prog. Theor. Phys. Suppl. \textbf{185}, 152 (2010).
\bibitem{Gasparyan:2011kg} A.~M.~Gasparyan, J.~Haidenbauer, and C.~Hanhart, Phys. Rev. C \textbf{85}, 015204 (2012).
\bibitem{Shanahan:2011su} P.~E.~Shanahan, A.~W.~Thomas, and R.~D.~Young, Phys. Rev. Lett. \textbf{107}, 092004 (2011).
\bibitem{Yamaguchi:2016kxa} Y.~Yamaguchi and T.~Hyodo, Phys. Rev. C \textbf{94}, 065207 (2016).
\bibitem{ParticleDataGroup:2024cfk} S.~Navas \textit{et al.} (Particle Data Group), Phys. Rev. D \textbf{110}, 030001 (2024).
\bibitem{Oller:1997ti} J.~A.~Oller and E.~Oset, Nucl. Phys. A \textbf{620}, 438 (1997); \textbf{652}, 407(E) (1999).
\bibitem{Weinberg:1990rz} S.~Weinberg, Phys. Lett. B \textbf{251}, 288 (1990); Nucl. Phys. B \textbf{363}, 3 (1991).
\bibitem{Petschauer:2013uua} S.~Petschauer and N.~Kaiser, Nucl. Phys. A \textbf{916}, 1 (2013).
\bibitem{deSwart:1963pdg} J.~J.~de~Swart, Rev. Mod. Phys. \textbf{35}, 916 (1963); \textbf{37}, 326(E) (1965).
\bibitem{Dover:1990id} C.~B.~Dover and H.~Feshbach, Ann. Phys. (N.Y.) \textbf{198}, 321 (1990).
\bibitem{Castillejo:1955ed} L.~Castillejo, R.~H.~Dalitz, and F.~J.~Dyson, Phys. Rev. \textbf{101}, 453 (1956).
\bibitem{Weinberg:1965zz} S.~Weinberg, Phys. Rev. \textbf{137}, B672 (1965).
\bibitem{Baru:2003qq} V.~Baru, J.~Haidenbauer, C.~Hanhart, Yu.~Kalashnikova, and A.~Kudryavtsev, Phys. Lett. B \textbf{586}, 53 (2004).
\bibitem{Hyodo:2013nka} T.~Hyodo, Int. J. Mod. Phys. A \textbf{28}, 1330045 (2013).
\bibitem{Sekihara:2014kya} T.~Sekihara, T.~Hyodo, and D.~Jido, Prog. Theor. Exp. Phys. \textbf{2015}, 063D04 (2015).
\bibitem{Haftel:1970zz} M.~I.~Haftel and F.~Tabakin, Nucl. Phys. A \textbf{158}, 1 (1970).
\bibitem{Badalian:1981xj} A.~M.~Badalian, L.~P.~Kok, M.~I.~Polikarpov, and Yu.~A.~Simonov, Phys. Rep. \textbf{82}, 31 (1982).
\bibitem{Epelbaum:2005pn} E.~Epelbaum, Prog. Part. Nucl. Phys. \textbf{57}, 654 (2006).
\bibitem{Du:2023hlu} M.-L.~Du  \textit{et al.}
Phys. Rev. Lett. \textbf{131}, 131903 (2023).
\bibitem{Khaustov:1999bz} P.~Khaustov \textit{et al.} (AGS E885 Collaboration), Phys. Rev. C \textbf{61}, 054603 (2000).
\end{thebibliography}
\end{document}